\pdfoutput=1
\documentclass[paper]{JFM-FLM_Au}
\usepackage[T1]{fontenc}
\usepackage[utf8]{inputenc}
\usepackage{amsmath,mathtools,bm}
\usepackage{xcolor}
\usepackage{array,tabularx}
\usepackage{microtype}
\usepackage[section, above]{placeins}
\newif\ifcleanauthorcopy
\cleanauthorcopytrue
\ifcleanauthorcopy
  \usepackage{etoolbox}
  \makeatletter
  \patchcmd{\@maketitle}{\vspace*{10\p@}\addvspace{4.6pc}}{\vspace*{10\p@}}{}%
    {\PackageError{author-presentation}{Title banner spacing not found}{Check supplied class version.}}
  \patchcmd{\@maketitle}{(Received xx; revised xx; accepted xx)\hfill}{}{}%
    {\PackageError{author-presentation}{Dummy history not found}{Check supplied class version.}}
  \def\authorpagefoot{\hbox to\textwidth{\hfil{\cppagefont\thepage}}}
  \def\ps@headings{\let\@mkboth\markboth
    \def\@oddhead{\hfil{\itshape\@righttitle}\hfil}%
    \def\@evenhead{\hfil{\itshape\@lefttitle}\hfil}%
    \def\@oddfoot{\authorpagefoot}%
    \def\@evenfoot{\authorpagefoot}%
    \def\sectionmark##1{\markboth{##1}{}}%
    \def\subsectionmark##1{\markright{##1}}}
  \def\ps@titlepage{\let\@mkboth\@gobbletwo
    \def\@oddhead{}\def\@evenhead{}%
    \def\@oddfoot{\authorpagefoot}\def\@evenfoot{\authorpagefoot}%
    \def\sectionmark##1{}\def\subsectionmark##1{}}
  \AtBeginDocument{\pagestyle{headings}}
  \makeatother
\fi
\makeatletter
\apptocmd{\appendix}{%
}{}{\PackageError{author-presentation}{Appendix hyperlink patch failed}{Check the supplied class.}}
\makeatother

\makeatletter\def\fps@table{!htbp}\makeatother
\newcolumntype{Y}{>{\raggedright\arraybackslash}X}
\newcolumntype{L}[1]{>{\raggedright\arraybackslash}p{#1}}
\newcommand{\kb}{k_{\mathrm B}}
\newcommand{\dd}{\,\mathrm d}

\newcommand{\vct}[1]{\boldsymbol{#1}}
\newcommand{\uvec}{\vct u}
\newcommand{\vvec}{\vct v}
\newcommand{\cvec}{\vct c}
\newcommand{\xvec}{\vct x}
\newcommand{\qvec}{\vct q}
\newcommand{\Pten}{\mathsfbi P}
\newcommand{\Iten}{\mathsfbi I}
\newcommand{\Ecal}{\mathcal E}
\newcommand{\Iset}{\mathcal I}

\newcommand{\Mach}{\mathit{Ma}}
\newcommand{\Knud}{\mathit{Kn}}
\newcommand{\Gammaf}{\rmGamma}

\hypersetup{pdftitle={Kinetic modelling and multiscale simulation of non-equilibrium CO2 flows},pdfauthor={Xiaoda Li, Yanbing Zhang, Denis Kravchenko, Elena Kustova and Lei Wu},pdfsubject={Kinetic modelling and multiscale simulation of non-equilibrium CO2 flows},colorlinks=true,linkcolor=blue,citecolor=blue,urlcolor=blue}

\lefttitle{Li, Zhang, Kravchenko, Kustova, Wu}
\righttitle{Reduced kinetics of carbon dioxide}

\title{Kinetic modelling and multiscale simulation of non-equilibrium CO$_2$ flows}

\author{Xiaoda Li\aff{1},
Yanbing Zhang\aff{1},
	Denis Kravchenko\aff{2},
	Elena Kustova\aff{2},
	Lei Wu\aff{1}
}

\affiliation{
	\aff{1}
	Department of Mechanics and Aerospace Engineering, Southern University of Science and Technology, Shenzhen 518055, China
	\aff{2}
	St Petersburg University, 7-9 Universitetskaya Embankment, St Petersburg 199034, Russia
}
 \corresau{Lei Wu, \email{wul@sustech.edu.cn}}

\begin{document}
\maketitle

\begin{abstract}
State-resolved kinetic simulation of non-equilibrium \(\text{CO}_2\) flows requires a separate distribution function for each internal state, making it computationally demanding. To address this challenge, we develop a reduced kinetic model for non-reacting, dilute \(\text{CO}_2\) flows that evolves four velocity distribution functions describing translational and rotational motions, as well as vibrational motions represented by two energy groups: the combined symmetric-stretch and bending modes, and the asymmetric-stretch mode. Based on the forced harmonic oscillator model, the proposed model can capture the distinct relaxation dynamics and energy exchange between the internal modes.
Comparisons with state-resolved direct simulation Monte Carlo demonstrate the accuracy of the present model in homogeneous relaxation, normal shocks, hypersonic cylinder flow, and flow over a Mars Pathfinder entry capsule. For the Mars Pathfinder case, further comparisons with a three-temperature macroscopic model highlight the importance of kinetic modelling in non-equilibrium flows. Moreover, coupled with the general synthetic iterative scheme, the reduced kinetic model facilitates efficient multiscale simulation, reaching steady state in the capsule cases using only $10\%$ of the core-hours required by the Monte Carlo simulation.
\end{abstract}
\section{Introduction}
\label{sec:introduction}

Humanity has set its sights on crewed Mars landing, a mission that demands reliable predictions of aerodynamic forces and surface heating during atmospheric entry \citep{Edquist2014,Armenise2016}. Upon entry, rapid compression elevates the translational temperature of CO\(_2\), which in turn drives excitation of rotational and vibrational modes \citep{Nagnibeda2009,Li2023}.
For CO\(_2\), symmetric-stretch, doubly degenerate bending, and asymmetric-stretch vibrational modes provide distinct pathways for internal energy exchange, giving rise to thermodynamic non-equilibrium. The Wang-Chang \& Uhlenbeck (WCU) equation provides a state-resolved kinetic description for these non-equilibrium phenomena by evolving velocity distribution functions for every internal energy state, resulting in a large coupled system of governing equations  \citep{WangChang1951}. 

Within a continuum framework, Kustova and co-workers developed multi-temperature models to describe CO$_2$ vibrational relaxation without evolving every internal-state population \citep{Kustova2006}. Their three-temperature model groups the near-resonant symmetric-stretch and bending modes under a common temperature, while treating the asymmetric stretch separately \citep{Kustova2020}. The hybrid multi-temperature approach evaluates energy-production terms from reconstructed level populations and state-to-state transfer rates \citep{Kosareva2022}, thus providing a molecular basis for the local exchange of vibrational energy. However, energy-production terms alone cannot determine how this energy is transported under a non-equilibrium molecular velocity distribution; consequently, macroscopic closures cannot reliably capture strong velocity-distribution non-equilibrium in rarefied regimes.

State-resolved direct simulation Monte Carlo (DSMC) can be viewed as a stochastic solver for the WCU equation, which tracks individual molecular transitions, yet achieving statistically converged solutions for multidimensional relaxing flows carries a heavy computational burden \citep{Bird1994,Zhang2014}. Furthermore, although DSMC is efficient for moderately to highly rarefied gas flows, it faces fundamental limitations in near-continuum regimes, due to the requirement that the cell size and time step must be smaller than the local molecular mean free path and mean collision time, respectively. This motivates compact kinetic models that simplify the internal-state representation while preserving the molecular transport physics governing rarefied flows and supporting efficient multiscale simulations. 

Many kinetic models have been developed and widely used. For monatomic gases, the Bhatnagar--Gross--Krook (BGK), ellipsoidal-statistical BGK (ES-BGK) and Shakhov models replace the Boltzmann collision integral with a relaxation term towards different prescribed target distributions \citep{Bhatnagar1954,Holway1966,Shakhov1968}. For molecular gases, kinetic models must additionally describe energy exchange between translational and internal degrees of freedom. \cite{Andries2000} extended the ES-BGK model and proved the H-theorem. \citet{Gorji2013} extended the Fokker--Planck approach to include rotational and vibrational relaxation, while \citet{Bernard2019} developed a BGK model with distinct relaxation rates for translational and internal modes. To reduce the computational cost associated with internal degrees of freedom, \citet{Dauvois2021} and \citet{Li2023} formulated kinetic models using separate reduced distributions for mass, rotational energy and vibrational energy; only one temperature is assigned to the vibrational mode. 
For CO$_2$, this representation does not resolve the distinct relaxation of the symmetric-stretch and bending group and the asymmetric-stretch mode. Extending the framework to CO$_2$ therefore requires separate distributions for these vibrational groups, together with energy--temperature relations based on the molecular energy levels and energy-production terms determined by state-to-state transition rates. Moreover, efficient multiscale solvers are needed, since hypersonic CO$_2$ flows can contain both near-continuum and rarefied regions.

The present work develops a reduced kinetic model and an efficient multiscale method for non-reacting dilute CO$_2$ flow. 
\S\ref{sec:reference} introduces the CO$_2$ molecular model and the state-resolved DSMC method.
\S\ref{sec:model} presents the reduced kinetic equations, the vibrational energy-exchange closure, the Chapman--Enskog limit and the model parameters.
\S\ref{sec:gsis} introduces the general synthetic iterative scheme (GSIS) to efficiently simulate multiscale gas flows \citep{CWF,Zhang2023_GSIS}.
\S\ref{sec:results} presents results for homogeneous relaxation, one-dimensional normal shocks, two-dimensional flow past a circular cylinder, and three-dimensional flow over a Mars entry capsule, demonstrating that our kinetic method is both accurate and efficient. Conclusions are drawn in \S\ref{sec:conclusions}.

\section{\texorpdfstring{CO$_2$}{CO2} molecular model and state-resolved DSMC}
\label{sec:reference}

In this section, we present the molecular model and state-resolved DSMC method for non-equilibrium CO$_2$ flows.
Throughout the study, CO$_2$ is assumed to be pure, dilute and non-reacting; electronic excitation and radiation are excluded. Rotation is represented by a continuous energy $I_r\geq0$ with two degrees of freedom.

\subsection{Vibrational states and energy grouping}\label{sec:states}
\begin{figure}[!tp]
 \centering
 \includegraphics[width=\linewidth]{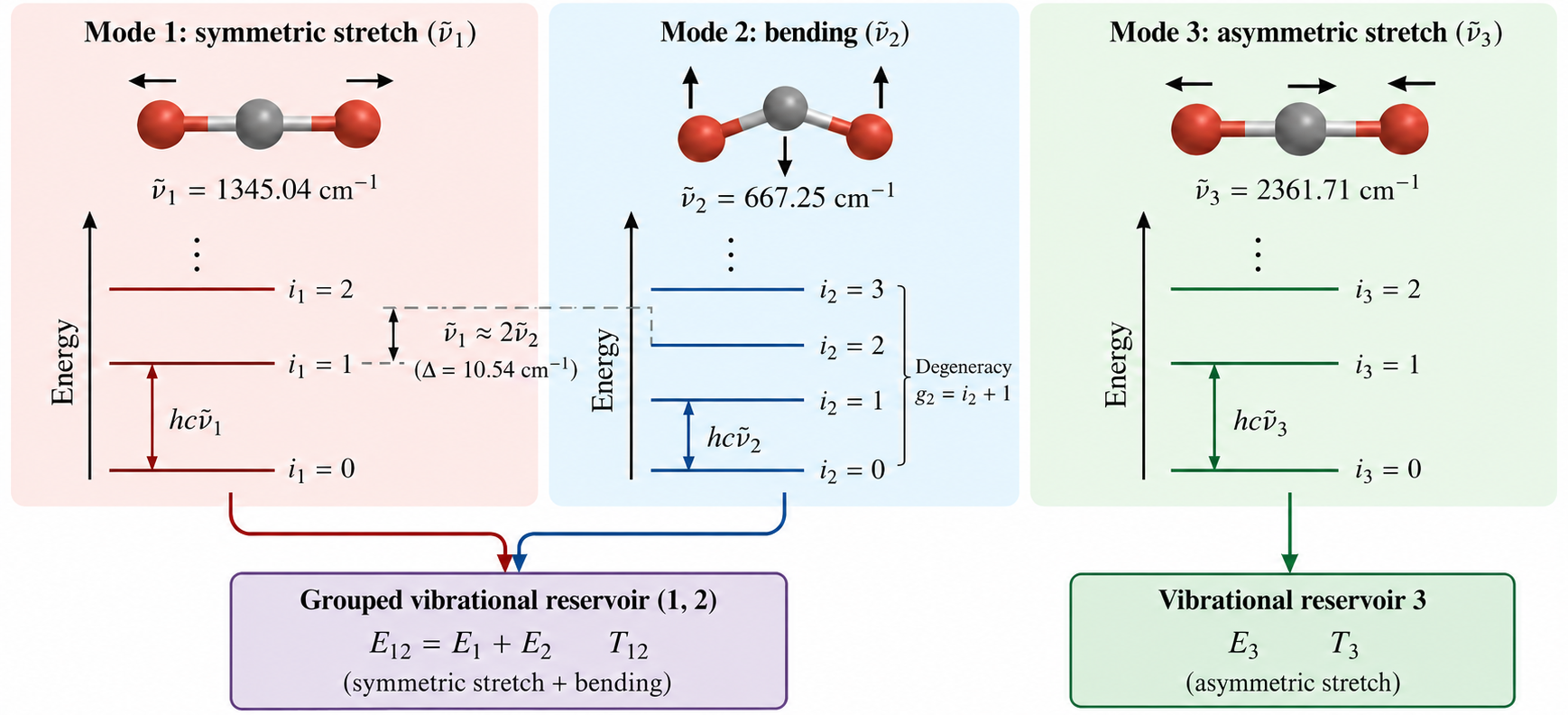}
 \caption{The symmetric-stretch, bending, and asymmetric-stretch vibrational modes of CO\(_2\), together with energy grouping.}
 \label{fig:co2modes}
\end{figure}

CO$_2$ is a linear triatomic molecule whose four vibrational degrees of
freedom correspond to three distinct modes: the symmetric stretch (mode 1),
the doubly degenerate bend (mode 2) and the asymmetric stretch (mode 3),
as shown in figure~\ref{fig:co2modes}. The bend mode contributes two degrees of
freedom because the CO$_2$ molecule can bend
in two perpendicular directions at the same frequency. To express the vibrational energy
in terms of the number of quanta in each mode, we adopt the harmonic
oscillator approximation, in which the energy levels within each mode
are equally spaced. The spacing in mode $j$ is $\epsilon_j=hc\widetilde\nu_j$,
where $\widetilde\nu_j$ is the wavenumber of that mode
($1345.04$, $667.25$ and $2361.71\,\mathrm{cm}^{-1}$ for modes 1, 2 and 3,
respectively), $h$ is Planck's constant and $c$ is the speed of light.

We truncate the infinite sequence of harmonic levels in each mode at a maximum
quantum number $L_j$. We choose $(L_1,L_2,L_3)=(50,125,30)$ so that,
at modal temperatures up to $10000\,\mathrm K$, the energy levels above $L_j$
account for less than $10^{-4}$ of the equilibrium population of mode $j$.
The admissible states form the finite Cartesian set
\begin{equation}
 \Iset=\{0,\ldots,L_1\}\mathbin{\times}\{0,\ldots,L_2\}
                  \mathbin{\times}\{0,\ldots,L_3\}.
 \label{eq:statebox}
\end{equation}
For a state $\boldsymbol i=(i_1,i_2,i_3)\in\Iset$, the second component
is the total number of bending quanta, $i_2=i_{2a}+i_{2b}$, where
$i_{2a}$ and $i_{2b}$ are the occupation numbers of the two perpendicular
bending vibrations. For a given $i_2$, there are $i_2+1$ possible pairs
$(i_{2a},i_{2b})$, all with the same bending energy $i_2\epsilon_2$.
The degeneracy of state $\boldsymbol i$ is therefore $g_{\boldsymbol i}=i_2+1$.

Since $\widetilde\nu_1-2\widetilde\nu_2=10.54\ \mathrm{cm}^{-1}$, the
exchange of one symmetric-stretch quantum for two bending quanta is nearly
resonant. Relaxation data indicate that modes 1 and 2 exchange energy with
each other much faster than they do with mode 3 \citep{Kustova2014}.
Following \citet{Kustova2020}, the reduced model assigns a common
vibrational temperature $T_{12}$ to modes 1 and 2 and a separate temperature
$T_3$ to mode 3. \citet{kravchenko2026aa} also assigned independent temperatures to the symmetric-stretch and bending modes, with the $VV_{1-2}$ exchange resolved explicitly; with the FHO rate coefficients and without appreciable dissociation, the difference between $T_1$ and $T_2$ stayed below $60\ \mathrm K$ and reached its maximum immediately behind the shock front, which supports the common temperature $T_{12}$ adopted here. With this grouping, the state energies relative to the
ground state are
\begin{equation}
 \epsilon_{12,\boldsymbol i}=i_1\epsilon_1+i_2\epsilon_2,
 \quad
 \epsilon_{3,\boldsymbol i}=i_3\epsilon_3,
 \label{eq:levelenergy}
\end{equation}
while the total vibrational energy is $
 \epsilon_{v,\boldsymbol i}
 =\epsilon_{12,\boldsymbol i}+\epsilon_{3,\boldsymbol i}$. 

At a temperature $x$, the specific energies $e_{12}(x)$ and $e_3(x)$ of the two vibrational groups are obtained by averaging the state energies over the corresponding finite-level Boltzmann populations,
\begin{equation}
 \begin{aligned}
 e_{12}(x)
 &= \frac{1}{m}
\frac{\displaystyle\sum_{i_1,i_2}(i_2+1)\epsilon_{12,\boldsymbol i}
          \exp(-\epsilon_{12,\boldsymbol i}/\kb x)}
         {\displaystyle\sum_{i_1,i_2}(i_2+1)
          \exp(-\epsilon_{12,\boldsymbol i}/\kb x)}, \\[4pt]
 e_3(x)
 &= \frac{1}{m} \frac{\displaystyle\sum_{i_3}\epsilon_{3,\boldsymbol i}
          \exp(-\epsilon_{3,\boldsymbol i}/\kb x)}
         {\displaystyle\sum_{i_3}
          \exp(-\epsilon_{3,\boldsymbol i}/\kb x)},
 \end{aligned}
 \label{eq:caloric}
\end{equation}
where $m$ is the mass of a CO$_2$ molecule, $\kb$ is Boltzmann's constant, and each sum extends over $0\leq i_j\leq L_j$. Given the local vibrational energies per unit volume $\Ecal_{12}$ and $\Ecal_3$ and the gas mass density $\rho$, the two vibrational temperatures are determined independently by inverting \eqref{eq:caloric}:
\begin{equation}
T_{12}=e_{12}^{-1}\!\left(\frac{\Ecal_{12}}{\rho}\right),
 \quad
T_3=e_3^{-1}\!\left(\frac{\Ecal_3}{\rho}\right).
 \label{eq:inversion}
\end{equation}

\subsection{Microscopic vibrational transitions}
\label{sec:microtransitions}

Vibrational relaxation involves energy exchange with translation through vibration--translation (VT) transitions and redistribution among vibrational modes through intermodal vibration--vibration (VV) transitions. Following the non-reacting CO$_2$ relaxation scheme of \citet{Kravchenko2026}, we retain three dominant channels for vibrational energy production, written in their de-excitation directions as
\begin{equation}
 \left.\begin{aligned}
 VT_2 &: (i_1,i_2,i_3)\longrightarrow(i_1,i_2-1,i_3),\\
 VV_{2-3} &: (i_1,i_2,i_3)\longrightarrow(i_1,i_2+3,i_3-1),\\
 VV_{1-2-3} &: (i_1,i_2,i_3)\longrightarrow(i_1+1,i_2+1,i_3-1),
 \end{aligned}\right\}
 \label{eq:transitions}
\end{equation}
together with their reverse (excitation) transitions. Here, the $VT_2$ channel exchanges a single bending quantum with translation and acts as the primary bridge between vibrational and translational energies, because the bending mode has the smallest energy spacing ($\widetilde\nu_2=667.25\,\mathrm{cm}^{-1}$). The $VV_{2-3}$ channel couples the asymmetric-stretch mode (mode~3) to the bending mode by converting one mode-3 quantum ($\widetilde\nu_3=2361.71\,\mathrm{cm}^{-1}$) into three bending quanta ($3\widetilde\nu_2\approx2002\,\mathrm{cm}^{-1}$), leaving an energy defect of only $\approx360\,\mathrm{cm}^{-1}$ that is much smaller than a direct single-quantum $VT_3$ jump. Similarly, the $VV_{1-2-3}$ channel couples mode~3 to both modes~1 and~2 by converting one mode-3 quantum into one symmetric-stretch quantum and one bending quantum ($\widetilde\nu_1+\widetilde\nu_2\approx2012\,\mathrm{cm}^{-1}$), providing a second near-resonant pathway between mode~3 and the $(1,2)$ group with a comparable energy defect ($\approx349\,\mathrm{cm}^{-1}$). The influence of the additional $VT_1$, $VT_3$ and $VV_{1-2}$ channels on the temperature is small, with global relative $L_2$ differences below $2\%$ in the sensitivity tests (see appendix~\ref{app:channelsensitivity} for normal shocks). Higher-order multi-quantum transitions are also neglected because they are expected to be less probable than those considered in the model.

In each transition of \eqref{eq:transitions}, one molecule changes its vibrational state while the vibrational state of its collision partner remains unchanged. Any change in vibrational energy is balanced by an equal and opposite change in the relative translational energy of the collision pair, ensuring conservation of total energy. In addition, we include resonant same-mode intermolecular VV exchanges for all three modes, in which one vibrational quantum of mode $j\in\{1,2,3\}$ is transferred between two colliding CO$_2$ molecules, $(i_j,i_j')\longrightarrow(i_j-1,i_j'+1)$, where $i_j$ and $i_j'$ denote the mode-$j$ quantum numbers of the two molecules. Under the harmonic-oscillator approximation, these exchanges conserve both the pair's translational energy and the combined vibrational energy in mode~$j$; hence they do not contribute directly to the homogeneous grouped-energy production, but they redistribute level populations within each mode and affect vibrational energy transport by transferring quanta between molecules of different velocities.

To quantify these transitions in molecular collisions, we introduce cross-sections that depend on the initial vibrational state and the incident relative energy. These cross-sections are constructed using an exponential approximation to the forced harmonic oscillator (FHO) model \citep{Adamovich1998,Kravchenko2026}. Let $p=0,1,2$ denote $VT_2$, $VV_{2-3}$ and $VV_{1-2-3}$, respectively. For a de-excitation $\boldsymbol i\to\boldsymbol j$, the cross-section is
\begin{equation}
 \sigma_{\boldsymbol i\boldsymbol j}^{\downarrow}(E)
 =\sigma_c(E)P_p(z_p),
 \quad \text{with} \quad
 z_p=n_{s,p}(\boldsymbol i)\eta_p(E),
 \label{eq:fhocrosssectionmain}
\end{equation}
where $E=\mu_rg^2/2$ is the incident relative energy, $g$ is the relative speed and $\mu_r=m/2$ is the reduced mass. Here $\sigma_c(E)$ is the inelastic carrier cross-section, $n_{s,p}$ is a state-dependent occupation factor and $\eta_p(E)$ is the dimensionless FHO driving parameter. The adopted transition factors, evaluated at $z=z_p$, are
\begin{equation}
 P_p(z)=
 \begin{cases}
 z\exp(-z), & p=0,2,\\
 \tfrac14z^2\exp(-2z/3), & p=1.
 \end{cases}
 \label{eq:fhofactorsmain}
\end{equation}
Their expressions, together with the carrier cross-section and the microscopic reciprocity relation for reverse transitions, are given in appendix~\ref{app:collision}. Transitions outside $\Iset$ or with insufficient incident energy have zero cross-section.

\subsection{State-resolved DSMC collision dynamics and sampling}
\label{sec:events}

The DSMC method represents a dilute gas by simulation particles and treats molecular transport and binary collisions in separate steps \citep{Bird1994}. Collisions are sampled from molecular cross-sections, allowing the velocity distribution and internal-state populations to evolve together.

The state-resolved DSMC calculations use a newly implemented CO$_2$ collision model in SPARTA \citep{Plimpton2019}, incorporating the microscopic transition network described in \S\ref{sec:microtransitions}. Each simulation particle carries position, velocity, continuous rotational energy and four oscillator occupations $(i_1,i_{2a},i_{2b},i_3)$, with the two bending components resolved separately. When a transition changes the bending level, the resulting component occupations are sampled uniformly from its $i_2+1$ possible partitions, consistently with the degeneracy $g_{\boldsymbol i}=i_2+1$.

The collision model comprises a variable-soft-sphere (VSS) background branch for angular scattering \citep{Koura1991} and stochastic translational--rotational energy redistribution \citep{Borgnakke1975,Bird1994}, together with the state-resolved FHO events for vibrational energy exchange described in \S\ref{sec:microtransitions}.

The background collision branch accounts for angular deflection and energy exchange between translation and rotation while preserving the vibrational state of each molecule. Its cross-section follows the VSS model \citep{Koura1991},
\begin{equation}
 \sigma_{\mathrm{VSS}}(g)=
 \frac{\upi d_{\mathrm{ref}}^2}{\Gammaf(5/2-\omega)}
 \left(\frac{2\kb T_{\mathrm{ref}}}{\mu_r g^2}\right)^{\omega-1/2},
 \label{eq:vsscrosssection}
\end{equation}
where $d_{\mathrm{ref}}=4.055\times10^{-10}\,\mathrm m$ is the reference diameter at the reference temperature $T_{\mathrm{ref}}=1000\,\mathrm K$, and $\omega=0.739$ is the viscosity index. The scattering angle is sampled using a VSS angular parameter of $1.38$. For each molecule in an accepted background collision, rotational redistribution is selected independently with a constant probability $P_r=0.147$; the \cite{Borgnakke1975} model then redistributes the continuous rotational energies stochastically while conserving the sum of the pair's relative translational energy and the participating rotational energies.

The background branch and all allowed vibrational events contribute to the pair collision weight through their respective cross-sections. For an unordered pair $A,B$, the total collision weight is
\begin{equation}
 W_{AB}=g\times\left[\sigma_{\mathrm{VSS}}(g)
  +\sum_{e\in\mathcal C_A}\sigma_e(E)
  +\sum_{e\in\mathcal C_B}\sigma_e(E)
  +\sum_{e\in\mathcal C_{AB}^{VV}}\sigma_e(E)\right],
 \label{eq:pairweight}
\end{equation}
where $\mathcal C_A$ and $\mathcal C_B$ contain allowed transitions with the indicated active molecule, and $\mathcal C_{AB}^{VV}$ contains same-mode intermolecular exchanges with both donor roles. Both excitation and de-excitation events are included, subject to the state-space and energy constraints.

Candidate collisions are accepted by rejection sampling using a common upper bound $W_{\max}\geq W_{AB}$, with acceptance probability $W_{AB}/W_{\max}$. Rather than re-estimating a cell-wise maximum dynamically, we prescribe a fixed global upper bound $W_{\max}=4.876\times10^{-14}\ \mathrm m^3\,\mathrm s^{-1}$, obtained analytically over the finite state set $\Iset$ and relative translational energies up to $E/\kb=10^6\ \mathrm K$. Specifically, because the VSS background weight $g\sigma_{\mathrm{VSS}}(g)\propto E^{1-\omega}$ (with the viscosity index $\omega=0.739$) and the inelastic carrier product both grow monotonically with $E$ while the transition factors $P_p(z)$ in \eqref{eq:fhofactorsmain} are uniformly bounded, summing their upper bounds at $E/\kb=10^6\ \mathrm K$ over the background branch and all allowed vibrational transitions (including reverse and same-mode exchanges; see appendix~\ref{app:collision}) yields a conservative global majorant, which is verified on every candidate pair during the simulation. Conditional on acceptance, one outcome is selected in proportion to its contribution to \eqref{eq:pairweight}; a vibrational event $e$ therefore has probability $g\sigma_e(E)/W_{AB}$. This construction gives a normalised collision rule for the competing background and vibrational processes \citep{Zhang2014}. Including both active-molecule roles ensures consistent counting of single-molecule transitions within unordered pairs.

For an accepted vibrational event, let $\Delta\epsilon_v$ denote the change in the combined vibrational energy of the pair. The outgoing relative translational energy is $E'=E-\Delta\epsilon_v$. Forward scattering is adopted for FHO events in the absence of a separately calibrated angular scattering law in the present model, so the relative velocity retains its direction while its magnitude changes according to
\begin{equation}
 \vvec_A'=\vvec_{\mathrm{cm}}
          +\tfrac12\sqrt{\frac{E'}{E}}\,(\vvec_A-\vvec_B),
 \quad
 \vvec_B'=\vvec_{\mathrm{cm}}
          -\tfrac12\sqrt{\frac{E'}{E}}\,(\vvec_A-\vvec_B),
 \label{eq:pairupdate}
\end{equation}
where $\vvec_{\mathrm{cm}}=(\vvec_A+\vvec_B)/2$ is the centre-of-mass velocity. This velocity and rotational energies remain unchanged, and the update conserves pair momentum and total energy. Same-mode intermolecular VV events have $\Delta\epsilon_v=0$ and therefore leave the velocities unchanged in this scattering realisation.

\subsection{Macroscopic moments and temperatures}
\label{sec:moments}

Both the DSMC cell sampling and the reduced kinetic formulation in \S\ref{sec:model} rely on the same definitions of macroscopic moments and temperatures. Let $N_{\boldsymbol i}(t,\xvec,\vvec,I_r)$ be the number distribution of molecules in vibrational state $\boldsymbol i$, where $\vvec$ is the molecular velocity and $I_r$ is the rotational energy. The local moment of a molecular quantity $\psi$ is
\begin{equation}
 \langle\psi\rangle
 =\sum_{\boldsymbol i\in\Iset}
  \int_{\mathbb R^3}\int_0^\infty
  \psi N_{\boldsymbol i}\,\dd I_r\,\dd\vvec.
 \label{eq:momentoperator}
\end{equation}
The number density, mass density and bulk velocity are $n=\langle1\rangle$,
$\rho=mn$ and $\uvec=\langle\vvec\rangle/n$, respectively. With
$\cvec=\vvec-\uvec$ denoting the peculiar velocity, the pressure tensor
is $\Pten=m\langle\cvec\cvec\rangle$, and the energy densities and heat
fluxes are
\begin{align}
 (\Ecal_t,\Ecal_r,\Ecal_{12},\Ecal_3)
 &=\left\langle
   \left(\tfrac12m|\cvec|^2,I_r,
         \epsilon_{12,\boldsymbol i},\epsilon_{3,\boldsymbol i}\right)
   \right\rangle,
 \label{eq:energies}\\
 (\qvec_t,\qvec_r,\qvec_{12},\qvec_3)
 &=\left\langle\cvec
   \left(\tfrac12m|\cvec|^2,I_r,
         \epsilon_{12,\boldsymbol i},\epsilon_{3,\boldsymbol i}\right)
   \right\rangle.
 \label{eq:heatmoments}
\end{align}

These energy densities give the translational and rotational
temperatures as
\begin{equation}
 T_t=\frac{2\Ecal_t}{3\rho R},\qquad
 T_r=\frac{\Ecal_r}{\rho R},
 \label{eq:trtemperatures}
\end{equation}
where $R=\kb/m$ is the gas constant, while $T_{12}$ and $T_3$ follow from the specific energies $\Ecal_{12}/\rho$ and $\Ecal_3/\rho$ via \eqref{eq:inversion}.
The translational pressure is $p_t=\operatorname{tr}(\Pten)/3=\rho RT_t$. We also define the temperature and energy related to the translational and rotational motions:
\begin{equation}
 T=\frac{3T_t+2T_r}{5},\qquad
 \Ecal_b\equiv\Ecal_t+\Ecal_r=\tfrac52\rho RT,
 \label{eq:bath}
\end{equation}
which will be used in the vibrational energy exchanges.
\section{Reduced kinetic model}
\label{sec:model}

This section presents the reduced kinetic model for non-reacting dilute CO$_2$ flows. Rather than evolving a separate distribution function for every vibrational state, we introduce four reduced velocity distribution functions that track mass, rotational energy and the two grouped vibrational energies. \S\ref{sec:velocitymodel} introduces these reduced distributions and the governing kinetic equations; \S\ref{sec:velocityrelaxation} specifies the velocity and rotational relaxation terms together with the collision time $\tau$; \S\ref{sec:sources} constructs the vibrational energy-exchange source terms from the FHO transition rates; and \S\ref{sec:parameters} derives the first-order multi-temperature Chapman--Enskog limit and summarises the model parameters.

\subsection{Reduced distributions and kinetic equations}
\label{sec:velocitymodel}

The state-resolved number distribution $N_{\boldsymbol i}(t,\xvec,\vvec,I_r)$ retains both molecular-velocity and internal-state information. Following the reduced-distribution approach \citep{Chu1965,Wu2015,Li2023}, we integrate $N_{\boldsymbol i}$ over rotational energy and sum over all vibrational states at fixed molecular velocity to define four reduced velocity distributions:
\begin{equation} \label{eq:reduceddistributions}
 (f_0,f_r,f_{12},f_3)= \sum_{\boldsymbol i\in\Iset}\int_0^\infty (m,I_r,\epsilon_{12,\boldsymbol i},\epsilon_{3,\boldsymbol i})N_{\boldsymbol i}\dd I_r.
\end{equation}
The mass distribution $f_0$ governs molecular translation, and its velocity moments yield the mass density, bulk velocity and pressure tensor,
\begin{equation}
 \rho=\int_{\mathbb R^3} f_0\dd\vvec, \quad
 \uvec=\frac{1}{\rho}\int_{\mathbb R^3}\vvec f_0\dd\vvec, \quad
 \Pten=\int_{\mathbb R^3}(\cvec\otimes\cvec)f_0\dd\vvec,
 \label{eq:reducedhydromoments}
\end{equation}
where $\cvec=\vvec-\uvec$ is the peculiar velocity, as well as the translational energy density and heat flux,
\begin{equation}
 \Ecal_t=\int_{\mathbb R^3}\tfrac12 c^2 f_0\dd\vvec, \quad
 \qvec_t=\int_{\mathbb R^3}\tfrac12 c^2\cvec f_0\dd\vvec.
 \label{eq:reducedtransmoments}
\end{equation}
Because $f_r$, $f_{12}$ and $f_3$ already carry the molecular energies of rotation, the $(1,2)$ vibrational group and mode~3 through \eqref{eq:reduceddistributions}, their zeroth and first moments in $\cvec$ directly give the corresponding internal energy densities and heat fluxes:
\begin{equation}
 \Ecal_a=\int_{\mathbb R^3}f_a\dd\vvec, \quad
 \qvec_a=\int_{\mathbb R^3}\cvec f_a\dd\vvec, \quad
 a\in\{r,12,3\}.
 \label{eq:reducedinternalmoments}
\end{equation}
The temperatures $T_t$, $T_r$, $T=(3T_t+2T_r)/5$, $T_{12}$ and $T_3$ follow from these energy densities via \eqref{eq:inversion}, \eqref{eq:trtemperatures} and \eqref{eq:bath}.

Inspired by the \cite{rykov1975model} model and subsequent kinetic models for polyatomic gases \citep{Wu2015,Li2021}, we model the evolution of the four reduced distributions by the closed kinetic system
\begin{equation}
 \left.\begin{aligned}
 \frac{\partial f_0}{\partial t}+\vvec\bcdot\nabla f_0
 &=\frac{g_0^t-f_0}{\tau}+\frac{g_0^b-g_0^t}{Z_r\tau}+S_0,\\
 \frac{\partial f_r}{\partial t}+\vvec\bcdot\nabla f_r
 &=\frac{g_r^t-f_r}{\tau}+\frac{g_r^b-g_r^t}{Z_r\tau}+S_r,\\
 \frac{\partial f_{12}}{\partial t}+\vvec\bcdot\nabla f_{12}
 &=\frac{g_{12}^t-f_{12}}{\tau}+\frac{g_{12}^b-g_{12}^t}{Z_r\tau}+S_{12},\\
 \frac{\partial f_3}{\partial t}+\vvec\bcdot\nabla f_3
 &=\frac{g_3^t-f_3}{\tau}+\frac{g_3^b-g_3^t}{Z_r\tau}+S_3.
 \end{aligned}\right\}
 \label{eq:kineticequation}
\end{equation}
Each right-hand side separates collisions into three physical contributions:
(i)~the first term relaxes the velocity distribution towards a target $g_a^t$ on the collision timescale $\tau$, relaxing deviatoric stress and heat fluxes while preserving local mass, momentum and the energy of every reservoir;
(ii)~the second term drives translational--rotational energy exchange towards a common bath target $g_a^b$ at temperature $T$ on the timescale $Z_r\tau$ (where $Z_r$ is the rotational collision number), preserving the combined translational--rotational energy $\Ecal_b$ and both vibrational energies; and
(iii)~the source term $S_a$ accounts for vibrational energy exchange among translation, rotation and the two vibrational groups while conserving mass, momentum and total energy.

\subsection{Relaxations of translational and rotational energy and heat flux}
\label{sec:velocityrelaxation}

To specify the relaxation targets $g_a^t$ and $g_a^b$ in \eqref{eq:kineticequation}, we first define the normalised Maxwellian at an arbitrary temperature $x>0$,
\begin{equation}
 M(x)=(2\upi Rx)^{-3/2}\exp\left(-\frac{c^2}{2Rx}\right).
 \label{eq:maxwellian}
\end{equation}
Following \citet{Shakhov1968} and \citet{Wu2015}, the target distributions combine $M(x)$ with linear heat-flux corrections:
\begin{equation}
 \left.\begin{aligned}
 G_0(x)&=\rho M(x)
 \left[1+\frac{(1-a_t)\qvec_t\bcdot\cvec}{5\rho(Rx)^2}
 \left(\frac{c^2}{Rx}-5\right)\right],\\
 G_\alpha(x,\bar e_\alpha)&=\bar e_\alpha G_0(x)
 +M(x)\frac{(1-a_\alpha)\qvec_\alpha\bcdot\cvec}{Rx},
 \quad \alpha\in\{r,12,3\},
 \end{aligned}\right\}
 \label{eq:targets}
\end{equation}
where the dimensionless parameters $a_\alpha$ ($\alpha\in\{t,r,12,3\}$) control the heat-flux relaxation rates: in a spatially homogeneous gas each heat flux decays independently as $\partial_t\qvec_\alpha=-a_\alpha\qvec_\alpha/\tau$, while off-diagonal coupling between translational and internal heat fluxes \citep{Li2021,Li2023} is neglected in this reduced closure.

For elastic velocity relaxation, the targets are $g_0^t=G_0(T_t)$ and $g_a^t=G_a(T_t,\bar e_a)$ with $(\bar e_r,\bar e_{12},\bar e_3)=(RT_r,e_{12}(T_{12}),e_3(T_3))$, which preserve the current energy of all four reservoirs. For translational--rotational exchange, the targets are $g_0^b=G_0(T)$ and $g_a^b=G_a(T,\bar e_a)$ with $\bar e_r=RT$ and the same vibrational energies $\bar e_{12}$ and $\bar e_3$, relaxing $T_t$ and $T_r$ towards $T$ while conserving $\Ecal_t+\Ecal_r$; taking the zeroth velocity moment of $(g_r^b-g_r^t)/(Z_r\tau)$ yields the macroscopic translational--rotational energy-exchange rate
\begin{equation}
 Q_r=\frac{\rho R(T-T_r)}{Z_r\tau}.
 \label{eq:rotationalrate}
\end{equation}

The collision time $\tau$ is determined from the shear viscosity
evaluated at the local translational temperature $T_t$ and the
translational pressure $p_t=\rho RT_t$,
\begin{equation}
  \tau=\frac{\mu(T_t)}{p_t}
      =\frac{\mu(T_t)}{\rho RT_t},
  \quad
  \mu(T_t)=\frac{5\kb T_t}{8\Omega^{(2,2)}(T_t)},
  \label{eq:viscosity}
\end{equation}
where the viscosity collision integral $\Omega^{(2,2)}(T_t)$ is
obtained from the power-law transport cross-section fits of
\citet{Kravchenko2026},
\begin{equation}
  \left.\begin{aligned}
  A_D(T_t)&=256.7\times10^{-20}
  \bigl(T_t/(1\ \mathrm K)\bigr)^{-0.244}\ \mathrm m^2,\\
  A_\eta(T_t)&=201.0\times10^{-20}
  \bigl(T_t/(1\ \mathrm K)\bigr)^{-0.239}\ \mathrm m^2,\\
  \Omega^{(2,2)}(T_t)&=
  \sqrt{\frac{\kb T_t}{8\upi\mu_r}}\,
  A_\eta(T_t)\,\Gammaf(4-0.239),
  \end{aligned}\right\}
  \label{eq:collisionintegrals}
\end{equation}
with $\Gammaf$ denoting the gamma function. This gives
$\mu(T_t)\propto T_t^{0.739}$, consistent with the VSS viscosity
exponent $\omega=0.739$ in \S\ref{sec:events}. The same
transport cross-section fits for $A_D$ and $A_\eta$ are also
used to construct the inelastic carrier cross-section
$\sigma_c(E)$ in appendix~\ref{app:collision}.

\subsection{Vibrational energy-exchange source terms}
\label{sec:populationclosure}
\label{sec:sources}

The source terms $(S_0,S_r,S_{12},S_3)$ in \eqref{eq:kineticequation} are constructed in three steps: (i)~reconstructing the vibrational level populations from $(T_{12},T_3)$, (ii)~evaluating the macroscopic energy-production rates $(R_{12},R_3)$ and the complementary bath-energy changes $(R_t^v,R_r^v)$, and (iii)~lifting these scalar rates into velocity space.

First, given the local vibrational temperatures $T_{12}$ and $T_3$ inverted from $\Ecal_{12}/\rho$ and $\Ecal_3/\rho$ via \eqref{eq:inversion}, we reconstruct the molecular population fraction in vibrational state $\boldsymbol i=(i_1,i_2,i_3)\in\Iset$ as the two-temperature Boltzmann distribution
\begin{equation}
 \pi_{\boldsymbol i}(T_{12},T_3)=\frac{g_{\boldsymbol i}}{Q_{12}(T_{12})Q_3(T_3)}
 \exp\!\left[-\frac{\epsilon_{12,\boldsymbol i}}{\kb T_{12}}-\frac{\epsilon_{3,\boldsymbol i}}{\kb T_3}\right],
 \label{eq:population}
\end{equation}
where $g_{\boldsymbol i}=i_2+1$, and $Q_{12}$ and $Q_3$ are the finite-level vibrational partition functions (matching the denominators of \eqref{eq:caloric}):
\begin{equation}
 Q_{12}(T_{12})=\sum_{i_1=0}^{L_1}\sum_{i_2=0}^{L_2}(i_2+1)\exp\!\left(-\frac{\epsilon_{12,\boldsymbol i}}{\kb T_{12}}\right),
 \quad
 Q_3(T_3)=\sum_{i_3=0}^{L_3}\exp\!\left(-\frac{\epsilon_{3,\boldsymbol i}}{\kb T_3}\right).
 \label{eq:momentmatch}
\end{equation}
By construction, \eqref{eq:population} maximises the vibrational entropy $-\kb\sum_{\boldsymbol i\in\Iset}\pi_{\boldsymbol i}\ln(\pi_{\boldsymbol i}/g_{\boldsymbol i})$ subject to normalisation and the exact local grouped energies $\Ecal_{12}/\rho$ and $\Ecal_3/\rho$.

Next, averaging the FHO transition cross-sections of \S\ref{sec:microtransitions} over a Maxwellian distribution of relative collision speeds at temperature $x$ gives the thermal rate coefficients
\begin{equation}
 k_{\boldsymbol i\boldsymbol j}(x)
 =\sqrt{\frac{8}{\upi\mu_r}}(\kb x)^{-3/2}
 \int_0^\infty E\sigma_{\boldsymbol i\boldsymbol j}(E)\exp\left(-\frac{E}{\kb x}\right)\dd E.
 \label{eq:thermalrate}
\end{equation}
For any de-excitation $\boldsymbol i\to\boldsymbol j$ with energy gap $\Delta=\epsilon_{v,\boldsymbol i}-\epsilon_{v,\boldsymbol j}>0$, microscopic reciprocity yields the reverse (excitation) rate coefficient
\begin{equation}
 k_{\boldsymbol j\boldsymbol i}(x)
 =\frac{g_{\boldsymbol i}}{g_{\boldsymbol j}}
 \exp\left(-\frac{\Delta}{\kb x}\right)k_{\boldsymbol i\boldsymbol j}(x).
 \label{eq:ratedb}
\end{equation}
Evaluating these rates at the translational--rotational bath temperature $x=T$, the forward and reverse volumetric transition rates for each reversible transition pair $\boldsymbol i\rightleftharpoons\boldsymbol j$ are
\begin{equation}
 J_{\boldsymbol i\boldsymbol j}^{+}=n^2\pi_{\boldsymbol i}k_{\boldsymbol i\boldsymbol j}(T),
 \quad
 J_{\boldsymbol i\boldsymbol j}^{-}=n^2\pi_{\boldsymbol j}k_{\boldsymbol j\boldsymbol i}(T),
 \label{eq:edgefluxes}
\end{equation}
where $n=\rho/m$. Summing the net transition rates weighted by the resulting change in each grouped energy over all allowed transitions of the $VT_2$, $VV_{2-3}$ and $VV_{1-2-3}$ channels in \eqref{eq:transitions} yields the volumetric energy-production rates \citep{Kosareva2022}:
\begin{equation}
 R_\alpha=\sum_{\boldsymbol i\to\boldsymbol j}
 (\epsilon_{\alpha,\boldsymbol j}-\epsilon_{\alpha,\boldsymbol i})
 (J_{\boldsymbol i\boldsymbol j}^{+}-J_{\boldsymbol i\boldsymbol j}^{-}),
 \quad \alpha\in\{12,3\},
 \label{eq:sourcecontraction}
\end{equation}
where each reversible transition pair is counted once. Resonant same-mode intermolecular VV exchanges conserve the combined modal energy of the collision pair and therefore make no direct contribution to $R_{12}$ or $R_3$.

Total-energy conservation requires an equal and opposite change $-(R_{12}+R_3)$ in the translational--rotational bath energy. We partition this change between translation and rotation in proportion to their degrees of freedom ($3:2$),
\begin{equation}
 R_t^v=-\frac35(R_{12}+R_3),
 \quad
 R_r^v=-\frac25(R_{12}+R_3),
 \label{eq:bathsplit}
\end{equation}
so that vibrational energy exchange produces equal direct increments in $T_t$ and $T_r$. (The minor difference from the translation-only FHO update in DSMC is quantified via the Chapman--Enskog analysis in \S\ref{sec:parameters}.)

Finally, the four scalar energy-exchange rates $(R_t^v,R_r^v,R_{12},R_3)$ are lifted into the kinetic equations \eqref{eq:kineticequation} using the isotropic Maxwellian $M(T_t)$:
\begin{equation}
 \left.\begin{aligned}
 S_0&=\frac{2R_t^v}{3RT_t}M(T_t)
       \left(\frac{c^2}{2RT_t}-\frac32\right),\\
 (S_r,S_{12},S_3)&=M(T_t)(R_r^v,R_{12},R_3).
 \end{aligned}\right\}
 \label{eq:sourcelifting}
\end{equation}
Taking velocity moments confirms that $\int S_0\dd\vvec=0$ and $\int \vvec S_0\dd\vvec=\vct 0$ (mass and momentum conservation), while $\int \tfrac12 c^2 S_0\dd\vvec=R_t^v$ and $\int (S_r,S_{12},S_3)\dd\vvec=(R_r^v,R_{12},R_3)$ (exact reproduction of the grouped energy-exchange rates and total-energy conservation). Because \eqref{eq:sourcelifting} is isotropic in $\cvec$, these sources make zero direct contribution to the deviatoric stress and heat fluxes.

\subsection{\texorpdfstring{Chapman--Enskog}{Chapman-Enskog} limit and model parameters}
\label{sec:parameters}

To verify the continuum behaviour of the kinetic system \eqref{eq:kineticequation} and connect it to the macroscopic closure in \S\ref{sec:gsis} and \S\ref{sec:gsiscapsule}, we perform a first-order multi-temperature Chapman--Enskog expansion in the regime where elastic and rotational relaxation are fast compared with macroscopic flow and vibrational relaxation. At zeroth order, translation and rotation share the bath temperature $T_t^{(0)}=T_r^{(0)}=T$ while the two vibrational groups retain independent temperatures $T_{12}$ and $T_3$, giving $f_0^{(0)}=\rho M(T)$, $f_r^{(0)}=\rho RT\,M(T)$ and $f_\alpha^{(0)}=\rho e_\alpha(T_\alpha)\,M(T)$ ($\alpha=12,3$). Accordingly, the collision time \eqref{eq:viscosity} reduces at leading order to $\tau^{(0)}=\mu(T)/p$, where $p=\rho RT$; because the elastic and rotational relaxation terms vanish at zeroth order, only $\tau^{(0)}$ enters the first-order balance, and the resulting transport coefficients depend on $\mu(T)$. Taking the momentum-flux and reservoir-energy moments of \eqref{eq:kineticequation} at first order yields the pressure tensor
\begin{equation}
 \Pten^{(1)}=(p-\zeta\nabla\bcdot\uvec)\Iten
 -\mu(T)\left[\nabla\uvec+(\nabla\uvec)^{\mathsf T}
 -\frac23(\nabla\bcdot\uvec)\Iten\right],
 \quad
 \zeta=\frac{4}{15}Z_r\mu(T),
 \label{eq:cepressure}
\end{equation}
where $\mu(T)$ is the shear viscosity and $\zeta$ is the bulk viscosity arising from finite-rate translation--rotation relaxation, $p_t^{(1)}-p=\rho R(T_t^{(1)}-T)=-\zeta\nabla\bcdot\uvec$.

Notice that the $3:2$ bath-energy partition \eqref{eq:bathsplit} cancels the vibrational source terms in the leading-order balance for $T_t-T_r$, so the relaxation pressure vanishes identically ($p_{\mathrm{rel}}=0$). By contrast, in the state-resolved DSMC rule \eqref{eq:pairupdate}, FHO events exchange energy solely with relative translation ($R_r^v=0$), which produces a first-order relaxation pressure $p_{\mathrm{rel}}=-\tfrac{4}{15}Z_r\tau(R_{12}+R_3)$ \citep{Nagnibeda2009}. Because rotational relaxation is much faster than vibrational relaxation in the multi-temperature regime, $|p_{\mathrm{rel}}|/p$ scales with the ratio of rotational to vibrational relaxation times and remains small, so this modelling difference introduces only minor discrepancies against DSMC, as confirmed in \S\ref{sec:results}.

Taking the first-order heat-flux moments of \eqref{eq:kineticequation} under the diagonal heat-flux closure \eqref{eq:targets} gives the four modal heat fluxes
\begin{equation}
 \qvec_t^{(1)}=-\kappa_t\nabla T, \quad
 \qvec_r^{(1)}=-\kappa_r\nabla T, \quad
 \qvec_{12}^{(1)}=-\kappa_{12}\nabla T_{12}, \quad
 \qvec_3^{(1)}=-\kappa_3\nabla T_3,
 \label{eq:ceheatfluxes}
\end{equation}
with thermal conductivities
\begin{equation}
 \kappa_t=\frac{5R\mu(T)}{2a_t}, \quad
 \kappa_r=\frac{R\mu(T)}{a_r}, \quad
 \kappa_\alpha=\frac{c_{v,\alpha}(T_\alpha)\mu(T)}{a_\alpha},
 \quad \alpha\in\{12,3\},
 \label{eq:ceconductivities}
\end{equation}
where $c_{v,\alpha}(T_\alpha)=\mathrm d e_\alpha/\mathrm d T_\alpha$ is the vibrational specific heat capacity of group~$\alpha$.

Finally, we specify the numerical parameters of the reduced model so that they remain consistent with the DSMC collision rules of \S\ref{sec:events}. The rotational collision number is calibrated at the reference temperature $T_0=2200\ \mathrm K$ from the Parker collision number $Z_P(T_0)=9.308$ for CO$_2$ \citep{Kustova2006} via $Z_r=(3\upi/20)Z_P(T_0)=4.386$, matching the near-equilibrium rotational relaxation rate of the DSMC Borgnakke--Larsen probability $P_r=0.147$. The heat-flux relaxation coefficients are set to $(a_t,a_r,a_{12},a_3)=(0.740,0.821,0.740,0.740)$, obtained by matching the diagonal relaxation rates of the four heat fluxes in a near-equilibrium VSS--Borgnakke--Larsen gas \citep{Wu2015,Li2021}; because the VSS exponent $\omega$ and $P_r$ are constant, these dimensionless ratios are temperature-independent and both $Z_r$ and $a_\alpha$ are held fixed across all simulations.

To avoid repeated quadrature of \eqref{eq:thermalrate} during flow simulations, the forward (de-excitation) FHO thermal rate coefficients are precomputed at $424$ temperature nodes spanning $100$--$10\,000\ \mathrm K$ and evaluated by linear interpolation of $\log k$ in $1/T$, while the reverse rates are computed on the fly from \eqref{eq:ratedb} to preserve exact detailed balance.
As an alternative acceleration strategy for future extensions to more complex vibrational--chemical kinetics, the grouped relaxation terms themselves can be approximated directly as smooth functions of $(T,T_{12},T_3)$ by machine-learning regression and evaluated at negligible computational cost \citep{Gorikhovskii2022}.

\section{Multiscale numerical methods}
\label{sec:gsis}

The kinetic equations are usually discretised in molecular velocity and physical space and advanced towards steady state by the conventional iterative scheme (CIS). This scheme is efficient when the Knudsen number is large. However, its convergence deteriorates as collisions become more frequent, because macroscopic disturbances propagate slowly through successive kinetic updates. The general synthetic iterative scheme (GSIS) accelerates convergence by coupling the kinetic iteration to macroscopic conservation and reservoir-energy equations \citep{CWF,Su2021GSIS,Zeng2023GSIS,Zhang2023_GSIS}. Below, both methods are introduced to solve the reduced kinetic system \eqref{eq:kineticequation}.

\subsection{Conventional iterative scheme}
\label{sec:cis}

In CIS, the steady kinetic equations \eqref{eq:kineticequation} are solved iteratively from an initial estimate by driving the imbalance between cell-face transport and local collisions to zero. On a finite-volume mesh in physical space and discrete velocity nodes $\vvec_\ell$ with quadrature weights $w_\ell$, let $f_{a,i\ell}^n$ denote the cell average of $f_a$ ($a\in\{0,r,12,3\}$) in cell $i$ at discrete velocity $\vvec_\ell$ and kinetic iteration $n$. Weighted summation over $\vvec_\ell$ yields the local density, momentum, reservoir energies and heat fluxes; for one- and two-dimensional flows, the transverse velocity components are integrated out following \citet{Chu1965}, with an auxiliary second-moment distribution supplying their contribution to $\Ecal_t$.

From the local macroscopic state at iteration $n$, we compute the temperatures, relaxation targets $g_a^{t,n}$ and $g_a^{b,n}$ (\S\ref{sec:velocityrelaxation}), collision time $\tau^n=\mu(T_t^n)/(\rho^n RT_t^n)$ and vibrational sources $S_a^n$ (\S\ref{sec:sources}). Writing the collision operator in gain--loss form gives
\begin{equation}
 C_a^n=\mathcal G_a^n-\frac{f_a^n}{\tau^n},
 \quad
 \mathcal G_a^n=
 \frac{(1-Z_r^{-1})g_a^{t,n}+Z_r^{-1}g_a^{b,n}}{\tau^n}+S_a^n,
 \quad a\in\{0,r,12,3\}.
 \label{eq:cisgain}
\end{equation}
To enforce exact discrete conservation under the velocity quadrature, the gain $\mathcal G_a^n$ is adjusted at each cell so that the discrete collision operator conserves mass, momentum and total energy while reproducing the prescribed reservoir energy-exchange rates.

For cell $i$ of volume $V_i$ (per unit span on planar meshes), the steady kinetic residual balances local collisions against convective fluxes across all cell faces $j\in\mathcal N_i$:
\begin{equation}
 \mathcal R_{a,i\ell}^n=C_{a,i\ell}^n
 -\frac{1}{V_i}\sum_{j\in\mathcal N_i}
 A_{ij}\,\xi_{ij,\ell}\,f_{a,ij\ell}^n,
 \label{eq:cisresidual}
\end{equation}
where $A_{ij}$ is the face area, $\vct n_{ij}$ is the outward unit normal and $\xi_{ij,\ell}=\vvec_\ell\bcdot\vct n_{ij}$. At interior faces, the face value $f_{a,ij\ell}^n$ is reconstructed to second order from the upwind cell centre using least-squares cell gradients and a smooth slope limiter with additional limiting near walls \citep{Zhang2023_GSIS}. At a stationary diffuse wall of temperature $T_w$, outgoing molecules ($\vvec_\ell\bcdot\vct n>0$) are extrapolated from the gas cell, whereas reflected molecules ($\vvec_\ell\bcdot\vct n<0$) follow an equilibrium Maxwellian at $T_w$ with rotational and vibrational energies accommodated to $T_w$, and the reflected density $\rho_w$ is fixed by zero net normal mass flux.
This full thermal accommodation of the rotational and vibrational modes to $T_w$ is adopted here as a modelling assumption (consistent with the DSMC wall boundary condition), given the limited current knowledge of internal-energy accommodation for polyatomic molecules on solid surfaces.

To advance from $f_a^n$ to $f_a^{n+1}=f_a^n+\delta f_a$, we hold $\mathcal G_a^n$ and $\tau^n$ fixed and form an implicit linear system for the increment $\delta f_{a,i\ell}$ using first-order upwind fluxes on the left-hand side:
\begin{equation}
 \left(\frac{1}{\Delta s}+\frac{1}{\tau_i^n}\right)\delta f_{a,i\ell}
 +\frac{1}{V_i}\sum_{j\in\mathcal N_i} A_{ij}
 \bigl(\xi_{ij,\ell}^{+}\delta f_{a,i\ell}
      +\xi_{ij,\ell}^{-}\delta f_{a,j\ell}\bigr)
 =\mathcal R_{a,i\ell}^n,
 \label{eq:cisimplicit}
\end{equation}
where $\xi^\pm=(\xi\pm|\xi|)/2$ and $\Delta s$ is a pseudo-time step (uniformly scaled as $C_{\mathrm{kin}}L_{\mathrm{ref}}/\sqrt{RT_\infty}$ with $C_{\mathrm{kin}}=100$ in multidimensional runs). Equation~\eqref{eq:cisimplicit} is inverted approximately by three pairs of forward and backward sweeps, with the linearised diffuse-wall mass balance updated between sweep pairs and zero increment at prescribed far-field inflows. At convergence, $\delta f_a\to0$ and \eqref{eq:cisimplicit} recovers the second-order steady balance $\mathcal R_{a,i\ell}=0$. 

\subsection{General synthetic iterative scheme}
\label{sec:gsiscoupling}

GSIS accelerates convergence by solving macroscopic balance equations obtained directly from velocity moments of \eqref{eq:kineticequation}. Taking the conserved moments and the zeroth moments of the three internal-energy distributions gives the six-component conservative system for $\boldsymbol U=(\rho,\rho\uvec,\Ecal,\Ecal_r,\Ecal_{12},\Ecal_3)^{\mathsf T}$:
\begin{equation}
 \left.\begin{aligned}
 \partial_t\rho+\nabla\bcdot(\rho\uvec)&=0,\\
 \partial_t(\rho\uvec)+\nabla\bcdot(\rho\uvec\uvec+\Pten)&=\vct0,\\
 \partial_t\Ecal+\nabla\bcdot(\Ecal\uvec+\Pten\bcdot\uvec+\qvec)&=0,\\
 \partial_t\Ecal_r+\nabla\bcdot(\Ecal_r\uvec+\qvec_r)&=Q_r+R_r^v,\\
 \partial_t\Ecal_{12}+\nabla\bcdot(\Ecal_{12}\uvec+\qvec_{12})&=R_{12},\\
 \partial_t\Ecal_3+\nabla\bcdot(\Ecal_3\uvec+\qvec_3)&=R_3,
 \end{aligned}\right\}
 \label{eq:macrobalances}
\end{equation}
where $\Ecal=\tfrac12\rho u^2+\Ecal_t+\Ecal_r+\Ecal_{12}+\Ecal_3$ is the total energy density, $\qvec=\qvec_t+\qvec_r+\qvec_{12}+\qvec_3$ is the total heat flux, $Q_r$ is the translational--rotational exchange rate \eqref{eq:rotationalrate}, and $(R_r^v,R_{12},R_3)$ are the FHO vibrational source rates of \S\ref{sec:sources}. The translational energy density is recovered algebraically as $\Ecal_t=\Ecal-\tfrac12\rho u^2-\Ecal_r-\Ecal_{12}-\Ecal_3$, which yields $T_t$, $T_r$ and $T=(3T_t+2T_r)/5$, while $T_{12}$ and $T_3$ follow from $\Ecal_{12}/\rho$ and $\Ecal_3/\rho$ via \eqref{eq:inversion}.

To close \eqref{eq:macrobalances} consistently with the kinetic solution across all regimes, we write $\Pten=p_t\Iten+\boldsymbol\sigma$ (with $p_t=\rho RT_t$) and decompose the deviatoric pressure tensor $\boldsymbol\sigma$ and the four modal heat fluxes $\qvec_\alpha$ ($\alpha\in\{t,r,12,3\}$) into a low-order constitutive part plus a high-order kinetic correction evaluated at the start $k$ of the outer cycle:
\begin{equation}
 \left.\begin{aligned}
 \boldsymbol\sigma^{\mathrm{syn}}(\boldsymbol U)
 &=\boldsymbol\sigma^L(\boldsymbol U)
   +\bigl[\boldsymbol\sigma^{\mathrm{kin},k}-\boldsymbol\sigma^L(\boldsymbol U^k)\bigr],\\
 \qvec_\alpha^{\mathrm{syn}}(\boldsymbol U)
 &=\qvec_\alpha^L(\boldsymbol U)
   +\bigl[\qvec_\alpha^{\mathrm{kin},k}-\qvec_\alpha^L(\boldsymbol U^k)\bigr],
 \end{aligned}\right\}
 \quad \alpha\in\{t,r,12,3\},
 \label{eq:gsistransport}
\end{equation}
where $\boldsymbol\sigma^{\mathrm{kin},k}=\Pten^k-p_t^k\Iten$ and $\qvec_\alpha^{\mathrm{kin},k}$ are the kinetic moments at state $\boldsymbol U^k$, and the low-order constitutive laws are
\begin{equation}
 \boldsymbol\sigma^L=-\mu(T)
 \left[\nabla\uvec+(\nabla\uvec)^{\mathsf T}
       -\frac23(\nabla\bcdot\uvec)\Iten\right],
 \quad
 \qvec_\alpha^L=-\kappa_\alpha\nabla T_\alpha,
 \quad \alpha\in\{t,r,12,3\}.
 \label{eq:gsisloworder}
\end{equation}
Here the shear viscosity $\mu(T)$ and modal thermal conductivities $\kappa_\alpha$ are taken directly from the first-order multi-temperature Chapman--Enskog limit \eqref{eq:cepressure}--\eqref{eq:ceconductivities} of the reduced kinetic system \eqref{eq:kineticequation}. Because \eqref{eq:macrobalances} evolves $\Ecal_t$ and $\Ecal_r$ separately with the explicit relaxation term $Q_r$, the isotropic non-equilibrium pressure $p_t-p=\rho R(T_t-T)$ automatically recovers the bulk-viscosity contribution $-\zeta\nabla\bcdot\uvec$ in \eqref{eq:cepressure} in the continuum limit, while $\qvec_t^L$ and $\qvec_r^L$ reduce to \eqref{eq:ceheatfluxes} as $T_t,T_r\to T$. During macroscopic inner iterations, the bracketed high-order corrections in \eqref{eq:gsistransport} remain fixed while the low-order terms respond immediately to $\boldsymbol U$, enabling rapid propagation of macroscopic waves and diffusive modes. On the discrete mesh, the same synthetic decomposition is applied to the interior and boundary numerical fluxes \citep{Zeng2023GSIS,Zhang2023_GSIS}: each face flux equals the kinetic moment flux at $\boldsymbol U^k$ plus the change in a model flux combining a Maxwellian half-space convective flux with \eqref{eq:gsistransport}, so that exact consistency with the discrete kinetic flux is preserved at $\boldsymbol U=\boldsymbol U^k$.

A new challenge for CO$_2$ flows in near-continuum regions is the stiffness and strong nonlinearity of the FHO vibrational source rates. Denoting the source vector of \eqref{eq:macrobalances} by $\boldsymbol S(\boldsymbol U)=(0,\vct0,0,Q_r+R_r^v,R_{12},R_3)^{\mathsf T}$, we evaluate both $\boldsymbol S$ and its exact Jacobian at $\boldsymbol U^k$ and linearise the source during the inner macroscopic solve as
\begin{equation}
 \boldsymbol S^{\mathrm{syn}}(\boldsymbol U)
 =\boldsymbol S(\boldsymbol U^k)
  +\boldsymbol J^k(\boldsymbol U-\boldsymbol U^k),
 \quad
 \boldsymbol J^k=\left.\frac{\partial\boldsymbol S}{\partial\boldsymbol U}\right|_{\boldsymbol U^k}.
 \label{eq:gsissourcelinearization}
\end{equation}
The Jacobian $\boldsymbol J^k$ incorporates the translational- and bath-temperature derivatives as well as the finite-level caloric derivatives $c_{v,\alpha}(T_\alpha)=\mathrm d e_\alpha/\mathrm d T_\alpha$ ($\alpha=12,3$) and is treated implicitly as a coupled cell block in the macroscopic solver. Refreshing $\boldsymbol S(\boldsymbol U^k)$ and $\boldsymbol J^k$ at each outer cycle ensures that the full nonlinear FHO relaxation rates are recovered upon convergence.

Once the inner macroscopic iterations produce an updated state $\boldsymbol U^*$, the macroscopic increment is transferred back to the four reduced distributions via
\begin{equation}
 f_a^{\mathrm{sync}}=f_a^k
  +\mathcal M_{a,h}(\boldsymbol U^*)
  -\mathcal M_{a,h}(\boldsymbol U^k),
 \quad a\in\{0,r,12,3\},
 \label{eq:gsissynchronization}
\end{equation}
where $\mathcal M_{a,h}$ is a discrete moment-matched Maxwellian constructed on the velocity quadrature.

In practice, each simulation starts from an initial macroscopic field, moment-matched distributions and five preparatory CIS iterations. Every GSIS outer cycle then consists of four steps: (i)~evaluating the kinetic high-order flux corrections and source Jacobian $\boldsymbol J^k$ from $f_a^k$; (ii)~advancing the synthetic macroscopic system \eqref{eq:macrobalances}--\eqref{eq:gsissourcelinearization} for $500$ implicit inner iterations at local CFL $100$ (unless a different inner budget is specified for a particular case); (iii)~synchronising the distributions via \eqref{eq:gsissynchronization}; and (iv)~performing two CIS updates (\S\ref{sec:cis}) to damp high-order kinetic errors. Convergence is declared when the volume-weighted relative $L_2$ changes in both $\rho$ and $T_t$ between successive complete outer cycles fall below $10^{-5}$, after which five additional CIS steps are run with the synthetic correction disabled to verify stationarity of the kinetic solution.

\section{Numerical results}
\label{sec:results}
To assess its reliability, the reduced kinetic model is compared with state-resolved DSMC for homogeneous relaxation, normal shocks and cylinder flow. The comparisons use the same molecular inputs and energy--temperature relations and examine macroscopic quantities. Furthermore, the kinetic solution for three-dimensional flow over a Mars entry capsule is compared with the prediction of DSMC and a three-temperature Navier--Stokes--Fourier (NSF-3T) macroscopic model to highlight the importance of a kinetic description in non-equilibrium flows. Numerical sensitivity tests are presented in appendix~\ref{app:numerics}.

\subsection{Homogeneous relaxation}
\label{sec:homogeneous}

The homogeneous gas has number density $n_0=2.740\times10^{21}\ \mathrm{m}^{-3}$ and zero mean velocity. Translation is initially Maxwellian, rotation follows its equilibrium distribution, and vibration follows \eqref{eq:population}. Two initial conditions are considered:
\begin{equation}
 \begin{aligned}
  &\text{H1 case:}\quad T_t(0)=T_r(0)=T_3(0)=3000\ \mathrm K,\quad T_{12}(0)=3150\ \mathrm K, \\
  &\text{H2 case:}\quad T_t(0)=T_r(0)=6000\ \mathrm K,\quad T_{12}(0)=T_3(0)=1000\ \mathrm K.
 \end{aligned}
\end{equation}
The H1 case corresponds to a $5\%$ perturbation of the $(1,2)$ vibrational group, while the H2 case gives a strongly non-equilibrium initial state.

The reduced-model trajectories are obtained by integrating the spatially homogeneous energy equations of the kinetic model, and the final common temperature is determined by total-energy conservation. The DSMC calculations use a cubic box of side $1\ \mathrm{mm}$ with $4^3$ collision cells, $65\,536$ particles and a time step of $20\ \mathrm{ns}$. Results are averaged over three independent realisations at each physical time.

\begin{figure}[!tp]
 \centering
 \includegraphics[width=1\linewidth]{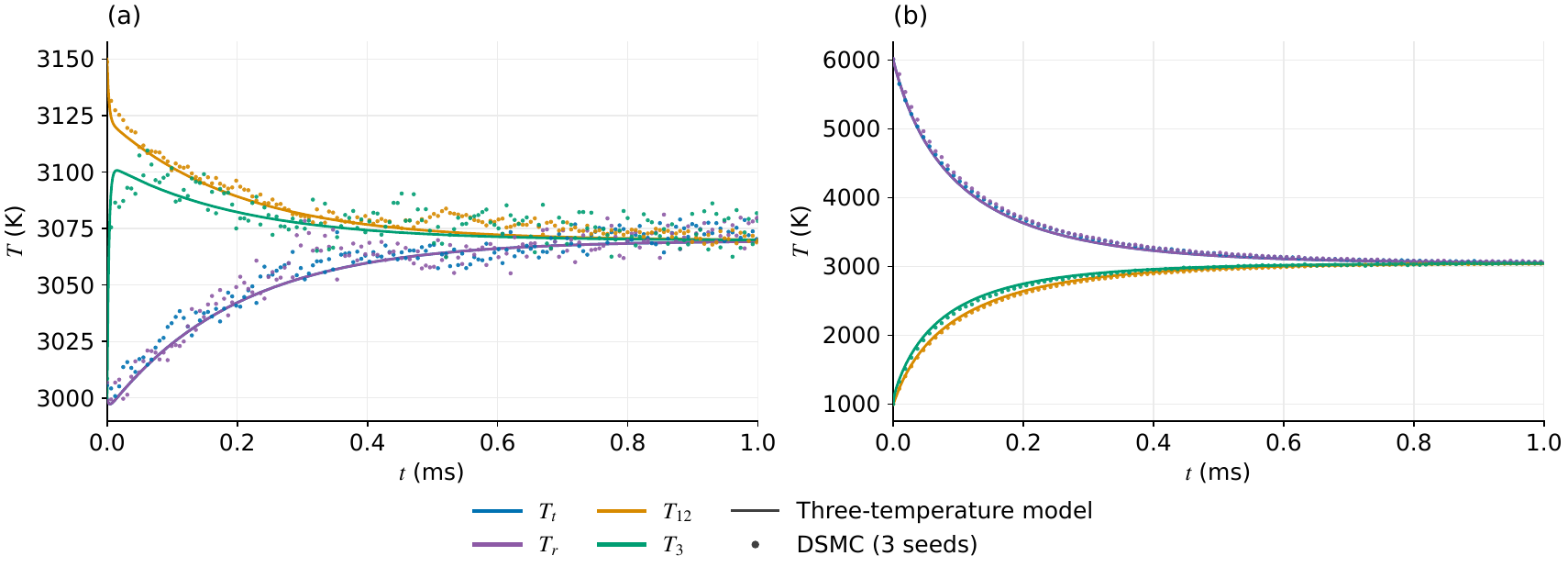}
 \caption{Homogeneous relaxation for (a) H1 and (b) H2.}
 \label{fig:homogeneous}
\end{figure}

Figure~\ref{fig:homogeneous} shows the relaxation of different temperatures for the two initial conditions, where good agreement between the kinetic model and DSMC simulation can be observed. In H1, the reduced model captures the rapid energy exchange between the two vibrational groups and the subsequent slower relaxation of all four temperatures towards a common equilibrium temperature. The transient difference between $T_3$ and $T_{12}$ in figure~\ref{fig:homogeneous}(b), despite their equal initial values, further supports the use of two distinct vibrational temperatures. This temperature separation becomes more pronounced in the normal-shock cases discussed below.

\subsection{Structure of normal shock waves}
\label{sec:shocks}

\begin{figure}[!tp]
 \centering
 \includegraphics[width=0.8\linewidth]{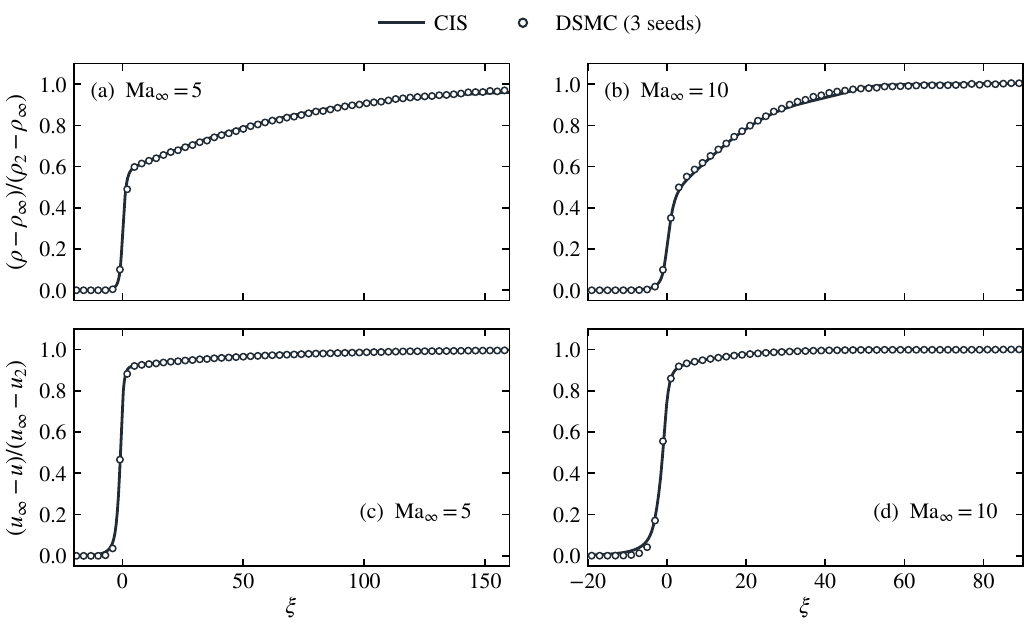}
 \caption{Normal-shock density and velocity at $\Mach_\infty=5$ and $10$. Density and velocity are normalised by their respective equilibrium jumps, where subscript 2 denotes flow variables in the downstream region.
 }
 \label{fig:shockhydro}
\end{figure}

\begin{figure}[!tp]
 \centering
 \includegraphics[width=0.8\linewidth]{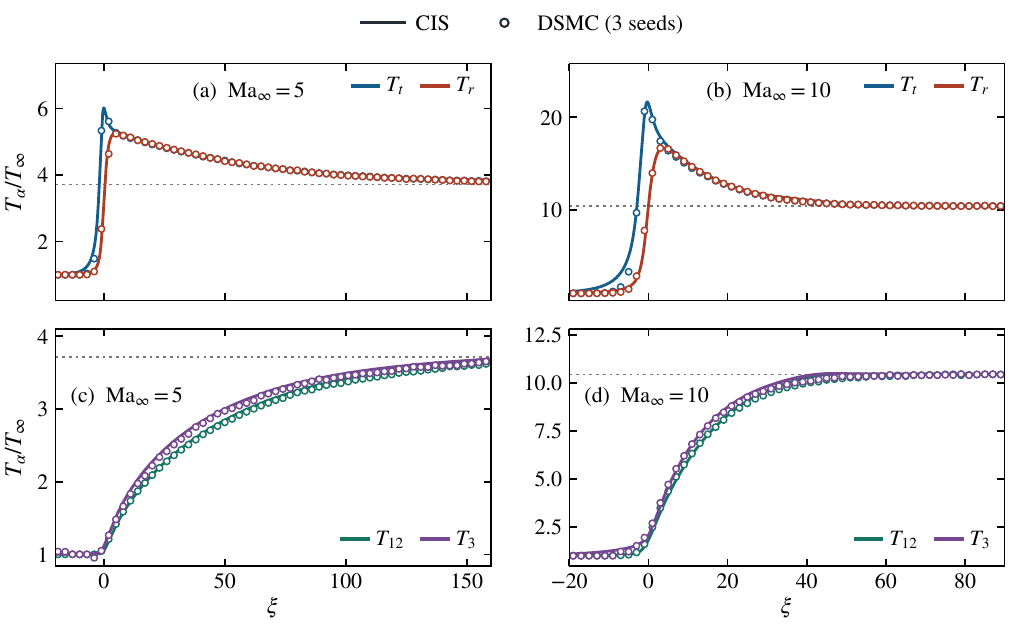}
 \caption{Normal-shock temperatures at $\Mach_\infty=5$ and $10$. Dotted lines indicate downstream equilibrium.}
 \label{fig:shocktemps}
\end{figure}

Planar normal shocks are considered at upstream equilibrium temperature $T_\infty=300\ \mathrm K$ and Mach numbers $\Mach_\infty=5$ and $10$. The Mach number uses the equilibrium acoustic speed of the finite-level gas,
\begin{equation}
 \Mach_\infty=\frac{u_\infty}{\sqrt{\gamma_\infty RT_\infty}},
 \quad
 \gamma_\infty=1+\frac{R}{\tfrac52R+c_{v,12}(T_\infty)+c_{v,3}(T_\infty)}.
 \label{eq:machdefinition}
\end{equation}
Equilibrium incoming distributions are prescribed at both boundaries, with the downstream state determined by the Rankine--Hugoniot relations using the equilibrium specific enthalpy $h(T)=\tfrac72RT+e_{12}(T)+e_3(T)$. Spatial distances are scaled by the upstream mean free length,
\begin{equation}
 \lambda_\infty=\tau_\infty\sqrt{2RT_\infty}
 =\frac{\mu(T_\infty)}{p_\infty}\sqrt{2RT_\infty},
 \label{eq:shockscale}
\end{equation}
which is $0.01\ \mathrm m$ at $p_\infty=0.5632\ \mathrm{Pa}$. The CIS calculations use $2801$ and $1481$ spatial nodes for Mach 5 and 10, respectively, with $161$ velocity nodes (the two transverse velocity components are integrated out) and maximum speeds of $5021$ and $8854\ \mathrm{m\,s^{-1}}$. The corresponding DSMC calculations use $8000$ and $15\,500$ collision cells, with time steps of $35.51$ and $11.29\ \mathrm{ns}$, respectively. DSMC results are averaged over three independent realisations, using the final $50\,000$ time steps of each run. The coordinate $\xi$ is shifted such that the peak of the DSMC translational temperature lies at the origin.

Figures~\ref{fig:shockhydro} and~\ref{fig:shocktemps} show that the gas density increases and the velocity decreases through the shock. Both translational and rotational temperatures exhibit overshoots, whereas vibrational excitation extends farther downstream. Increasing the Mach number strengthens the overshoots and accelerates vibrational energy exchange, allowing the vibrational temperatures to approach equilibrium over a shorter distance. The two vibrational temperatures follow distinct profiles during excitation and become nearly equal only near equilibrium. Comparisons with DSMC show that the reduced model captures both the sharp compression and the extended relaxation region at the two Mach numbers.

\subsection{Flow around a circular cylinder}
\label{sec:cylinder}

We consider 2D hypersonic CO$_2$ flow around a circular cylinder to assess the model in the presence of shock and gas--surface interactions. The freestream gas is in equilibrium at $T_\infty=300\ \mathrm K$ and $\Mach_\infty=10$. The three cases use freestream pressures of $10$, $2$ and $1\ \mathrm{Pa}$, corresponding to radius-based Knudsen numbers $\Knud_R=0.01$, $0.05$ and $0.1$, respectively. The cylinder radius is determined from
\begin{equation}
 R_c=\frac{\lambda_\infty}{\Knud_R}
 =\frac{\mu(T_\infty)}{p_\infty\Knud_R}
  \sqrt{2RT_\infty},
 \label{eq:cylinderkn}
\end{equation}
where $\lambda_\infty$ is defined in \eqref{eq:shockscale}. All three cases therefore have the same cylinder radius. The stationary cylinder wall is fully accommodating and diffusely reflecting, with $T_w=300\ \mathrm K$. The cylinder is centred at $(x,y)=(0,0)$, the freestream flows in the positive $x$ direction, and the outer computational boundary is located at $r=10R_c$.

For all three Knudsen numbers, GSIS uses $144\,000$ spatial cells, arranged as $200$ radial by $720$ circumferential cells, with a $61\times61$ nonuniform velocity grid. A CFL number of $100$ is used for both kinetic and macroscopic pseudo-time stepping \citep{Zhang2023_GSIS}. DSMC uses a Cartesian mesh with $156\,392$ gas cells, refined in successive levels as the distance to the cylinder wall decreases. The physical time step is $10^{-8}\ \mathrm s$, and the number of simulation particles is approximately $9\times10^7$. And the results of DSMC are averaged over three independent realisations.

\begin{figure}[!tp]
 \centering
 \includegraphics[width=0.8\linewidth]{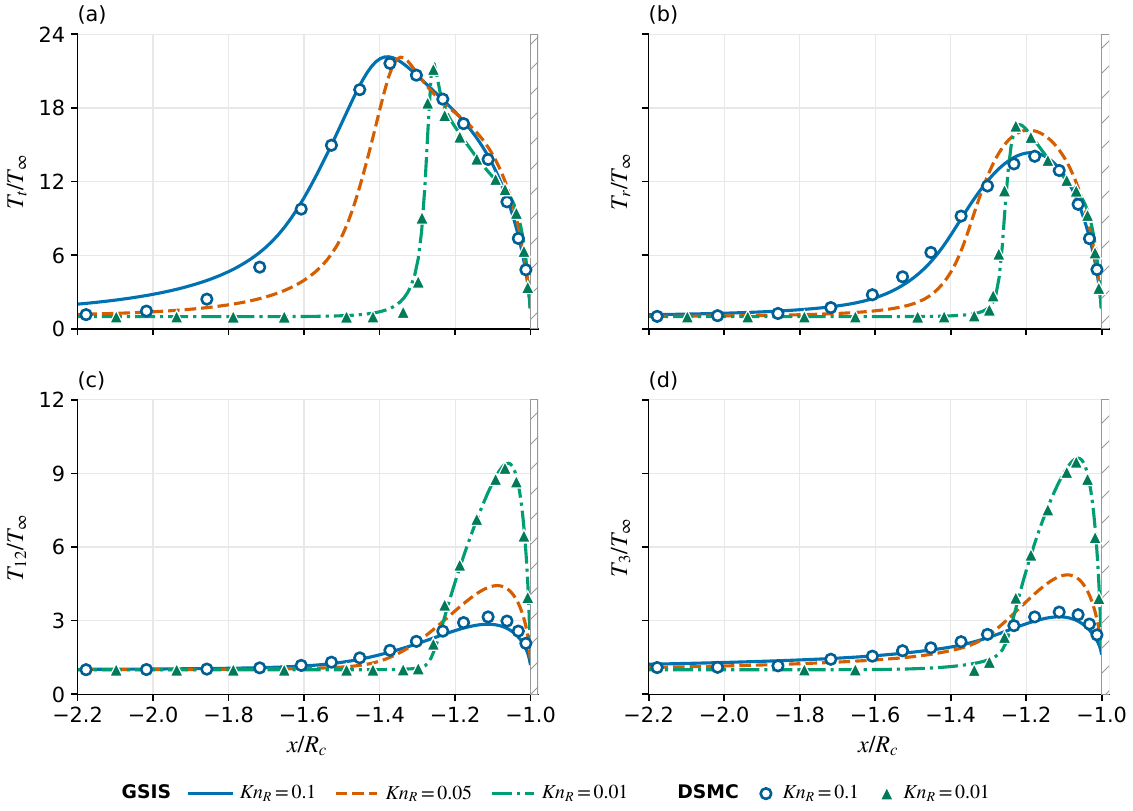}
 \caption{Windward centreline temperatures. Hatching denotes the cylinder.}
 \label{fig:cylindercrosskn}
\end{figure}

\begin{figure}[!tp]
 \centering
 \includegraphics[width=0.8\linewidth]{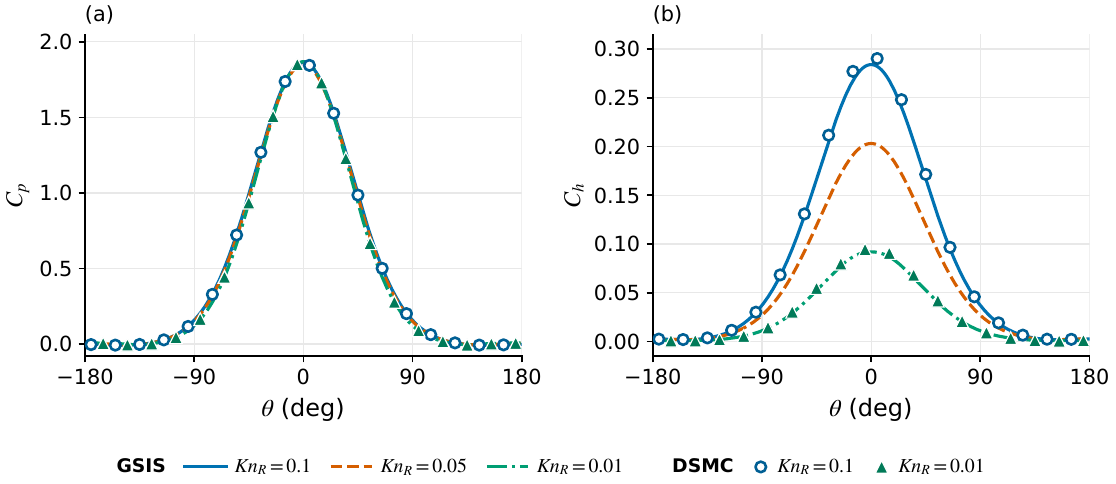}
 \caption{Surface coefficients: (a) pressure $C_p$; (b) heat transfer $C_h$.}
 \label{fig:cylindercrosswall}
\end{figure}

Figure~\ref{fig:cylindercrosskn} compares the windward centreline temperatures at $\Knud_R=0.1$, $0.05$ and $0.01$. Decreasing the Knudsen number confines the temperature rise to a narrower region closer to the cylinder. The translational peaks remain comparable, whereas rotational heating and, especially, vibrational excitation become stronger as more frequent collisions promote energy transfer to the internal modes. In all three cases, the vibrational maxima occur closer to the wall than the translational and rotational maxima, reflecting delayed excitation after compression. Appreciable temperature separation persists even at $\Knud_R=0.01$: stronger vibrational excitation accompanies a rapid cooling of the bath near the wall, and the reservoirs respond over different relaxation distances. Compared with DSMC, GSIS predicts similar temperature profiles at $\Knud_R=0.01$, but the translational temperature starts to rise farther upstream and the vibrational temperature peaks are slightly lower at $\Knud_R=0.1$.

Figure~\ref{fig:cylindercrosswall} compares the surface momentum and energy transfer using the pressure and heat-transfer coefficients
\begin{equation}
 C_p(\theta)=\frac{p_w(\theta)-p_\infty}{\tfrac12\rho_\infty u_\infty^2},
 \qquad
 C_h(\theta)=\frac{q_w(\theta)}{\tfrac12\rho_\infty u_\infty^3},
 \label{eq:wallcoefficients}
\end{equation}
where $q_w$ includes translational, rotational and vibrational contributions and is positive towards the wall. The angle $\theta=0$ denotes the windward stagnation point and $\theta=\pm180^\circ$ the leeward point. The $C_p$ profiles nearly coincide at all three Knudsen numbers, whereas $C_h$ decreases substantially as the Knudsen number falls. This difference reflects the greater sensitivity of heat transfer to the thermal-layer structure and energy exchange among the molecular modes. Compared with DSMC, GSIS reproduces both surface coefficients closely at $\Knud_R=0.1$ and $0.01$.

\subsection{Three-dimensional flow over a Mars entry capsule}
\label{sec:gsiscapsule}

To examine the importance of kinetic transport in rarefied flow, the solution of our reduced model is compared with the results solved using DSMC and a three-temperature Navier--Stokes--Fourier (NSF-3T) model employing the multi-temperature vibrational energy-production formulation of \citet{Kustova2020} and \citet{Kosareva2022}.
This NSF-3T model assumes $T_t=T_r=T$ at leading order and solves the mass, momentum, total-energy and two vibrational-energy equations, using the same finite-level caloric relations and FHO source terms as the reduced kinetic model. 
Rather than adopting the full multi-temperature transport-coefficient expressions of \citet{Kustova2020}, its first-order stress and heat-flux closures intentionally use the exact Chapman--Enskog transport limit \eqref{eq:cepressure}--\eqref{eq:ceconductivities} of the present reduced kinetic model: the shear viscosity $\mu(T)$, the bulk viscosity $\zeta=4Z_r\mu(T)/15$, zero relaxation pressure ($p_{\mathrm{rel}}=0$), and the thermal conductivities $\kappa_b=\kappa_t+\kappa_r$ (for the combined translational--rotational heat flux), $\kappa_{12}$ and $\kappa_3$. Any differences relative to GSIS therefore isolate non-equilibrium kinetic transport rather than differing transport properties or vibrational relaxation rates.
The reduced kinetic model instead evolves translational and rotational energies separately. To reduce differences associated with wall slip and temperature jump, the NSF-3T model uses the tangential gas velocity and temperatures $T$, $T_{12}$ and $T_3$ from the corresponding GSIS solution as wall boundary conditions, with zero normal velocity.

A Mars Pathfinder-type capsule with reference radius $R_c=1.325\ \mathrm m$ is considered at zero angle of attack. The freestream is in equilibrium at $T_\infty=300\ \mathrm K$ and $\Mach_\infty=10$. The cases $\Knud_R=0.1$ and $0.01$ use freestream densities of $7.4997\times10^{-7}$ and $7.4997\times10^{-6}\ \mathrm{kg\,m^{-3}}$, respectively. The stationary wall is fully diffuse at $T_w=300\ \mathrm K$. We use axisymmetric solvers for GSIS, DSMC and the macroscopic model. In the meridional half-plane, the GSIS and DSMC meshes each contain $36\,000$ spatial cells, while the mesh for the macroscopic model contains $257\,642$ cells. GSIS discretises the three-dimensional molecular velocity space on an unstructured grid of $8\,704$ quadrature points, and DSMC uses approximately $1.2\times10^8$ simulation particles.

\begin{figure}[!tp]
 \centering
 \includegraphics[width=0.95\linewidth]{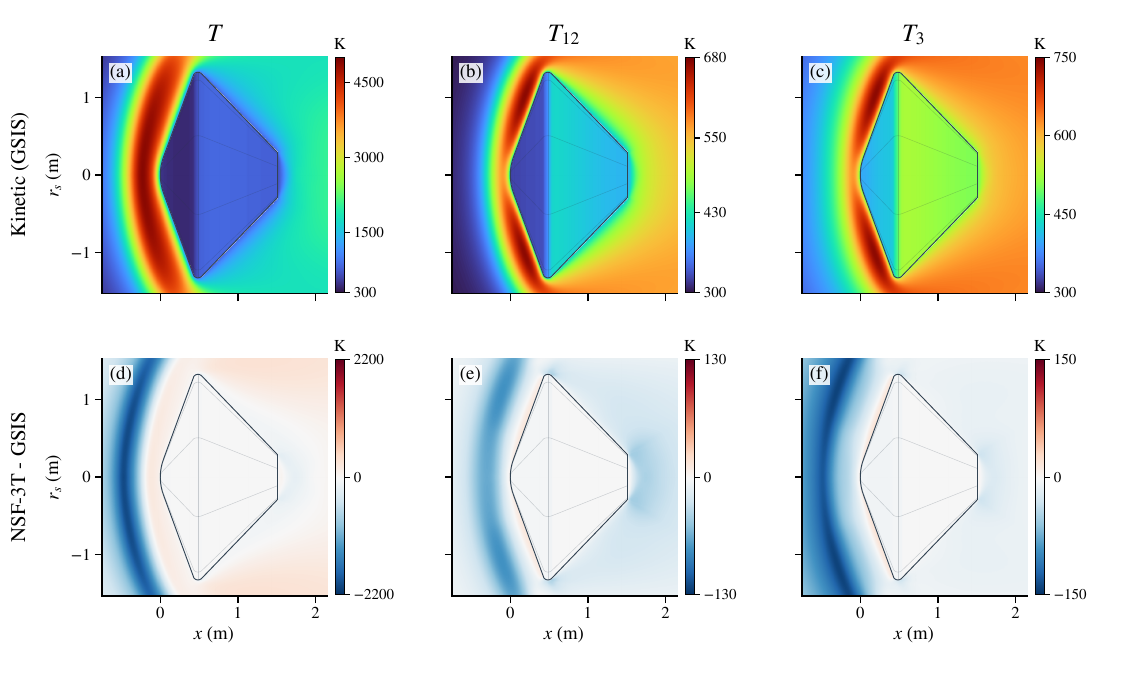}
 \caption{Meridional temperature fields at $\Knud_R=0.1$: (a--c) GSIS; (d--f) macroscopic-level differences between the NSF-3T model and our model.}
 \label{fig:gsiscapsulefields}
\end{figure}

\begin{figure}[!tp]
 \centering
 \includegraphics[width=0.95\linewidth]{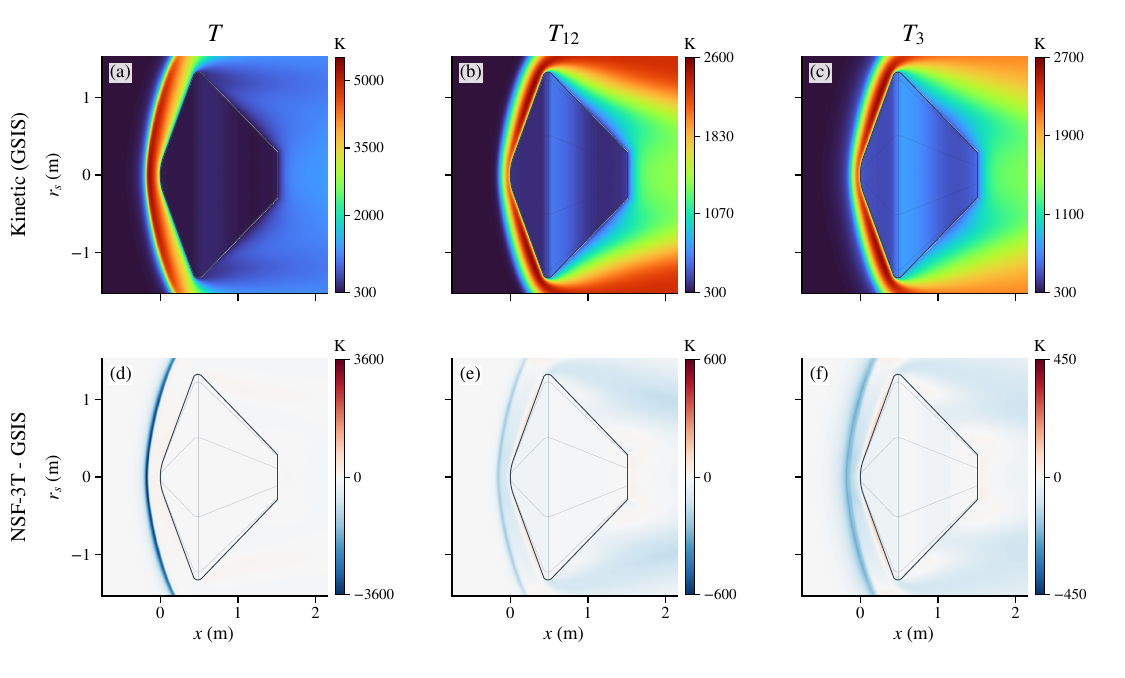}
 \caption{Meridional temperature fields at $\Knud_R=0.01$: (a--c) GSIS; (d--f) macroscopic-level differences between the NSF-3T model and our model.}
 \label{fig:gsiscapsulefields001}
\end{figure}

\begin{figure}[!tp]
 \centering
     \includegraphics[width=0.95\linewidth]{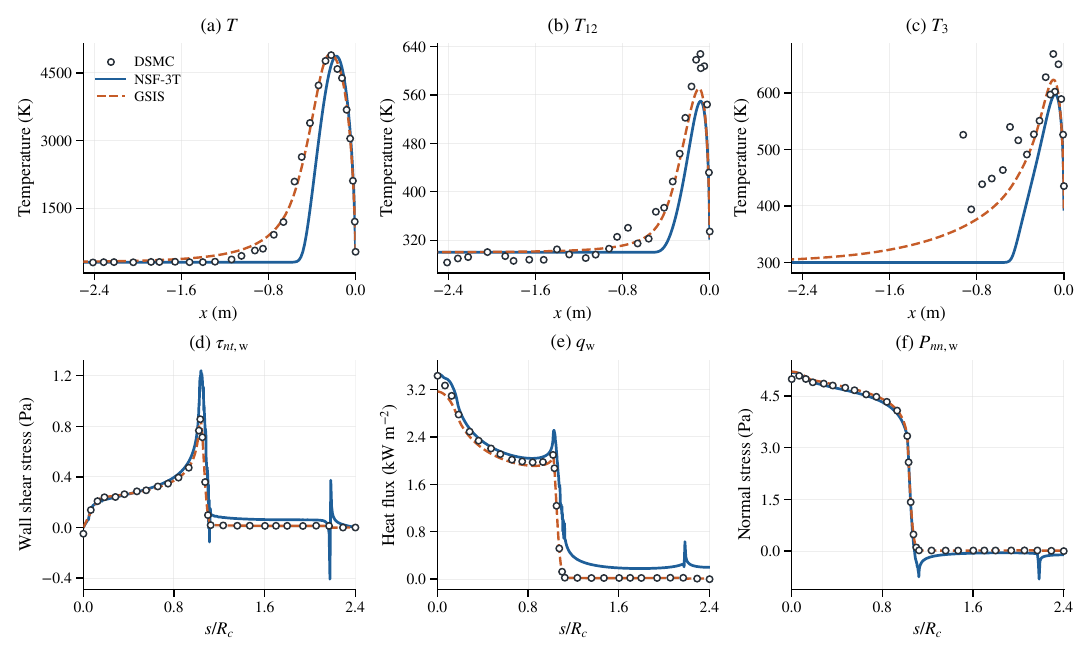}
 \caption{Centreline temperatures (a--c), wall shear stress (d), heat flux (e) and normal stress (f) from DSMC, GSIS and the NSF-3T model at $\Knud_R=0.1$. 
 }
 \label{fig:gsiscapsuleaxis}
\end{figure}

\begin{figure}[!tp]
 \centering
 \includegraphics[width=0.95\linewidth]{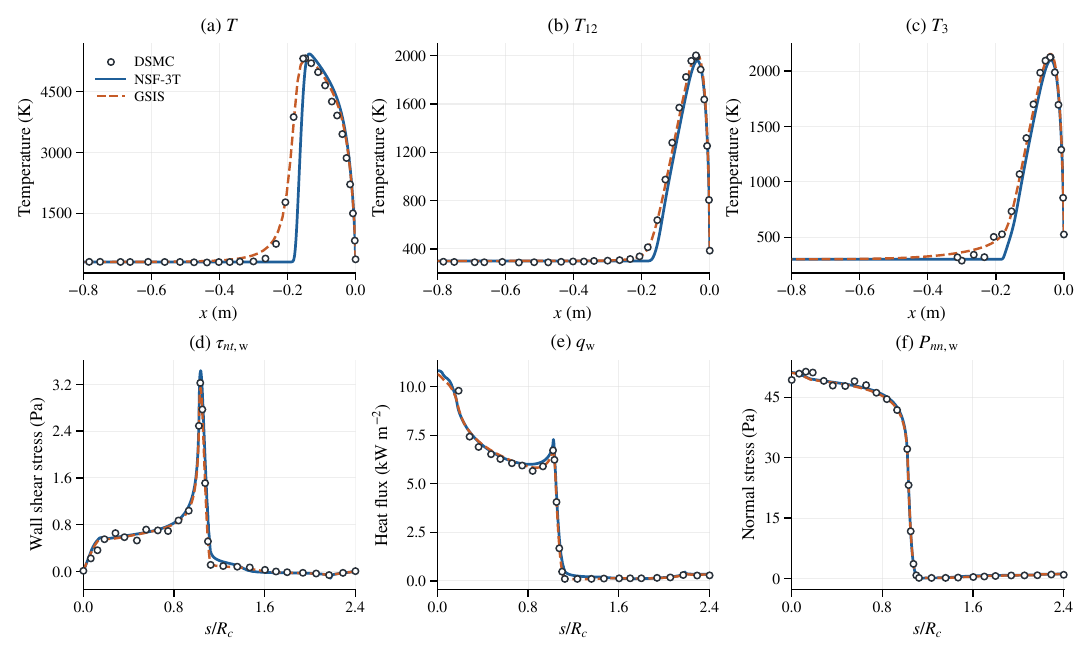}
 \caption{Centreline temperatures (a--c), wall shear stress (d), heat flux (e) and normal stress (f)
from DSMC, GSIS and the NSF-3T model at $\Knud_R=0.01$.}
 \label{fig:gsiscapsuleaxis001}
\end{figure}

Figures~\ref{fig:gsiscapsulefields} and~\ref{fig:gsiscapsulefields001} show that the translational--rotational bath temperature $T$ peaks upstream of the stagnation point, while both vibrational temperatures continue to rise behind the shock. The region of high vibrational temperature extends along the forebody towards the shoulder, reflecting the slower response of vibration to compression compared with translation and rotation. As rarefaction increases, the temperature rise across the bow shock begins farther upstream and extends over a wider region. The temperature jumps between the gas and the wall also become more pronounced along the capsule surface, particularly for $T_3$.

Figures~\ref{fig:gsiscapsuleaxis} and~\ref{fig:gsiscapsuleaxis001} show the comparison of both models with DSMC for the windward centreline temperatures and surface loads, and the scatter in the DSMC estimates of $T_3$ in figure~\ref{fig:gsiscapsuleaxis}(c) is attributed to the small number of sampled molecules in excited states of mode~3, particularly upstream. At $\Knud_R=0.01$, the NSF-3T model reproduces the DSMC wall stresses and heat flux well, but predicts a steeper temperature rise closer to the capsule because it does not fully capture non-equilibrium transport across the shock front. At $\Knud_R=0.1$, even with the slip velocity and gas-side temperatures at the wall taken from GSIS, the NSF-3T model substantially underestimates the upstream extent of the bow shock and deviates considerably from DSMC in surface loads near the shoulder and over the afterbody. Besides, a notable feature of the NSF-3T solution at $\Knud_R=0.1$ in figures~\ref{fig:gsiscapsuleaxis}(d--f) is the appearance of sharp spikes in $\tau_{nt,w}$, $q_w$ and $P_{nn,w}$ near the shoulder ($s/R_c\approx1.0$) and the sharp rear base corner ($s/R_c\approx2.2$), accompanied by negative normal stresses $P_{nn,w}<0$. In these strongly rarefied expansion regions, the local gas pressure is very low while steep velocity and temperature gradients develop across the rapid geometric turns, including an abrupt change in the prescribed tangential slip velocity across the base corner. Under the linear first-order constitutive laws \eqref{eq:cepressure}--\eqref{eq:ceheatfluxes}, such steep gradients generate sharp load overshoots and allow the viscous and bulk normal stresses to exceed the local hydrostatic pressure, yielding unphysical tensile normal stresses. By describing non-equilibrium molecular transport through velocity distribution functions, the reduced kinetic model reproduces the DSMC temperature profiles and surface load distributions well at both Knudsen numbers. Moreover, with GSIS acceleration, it reaches steady state in the present axisymmetric cases using only $10\%$ of the core-hours required by DSMC, which makes the framework practical for a wider range of three-dimensional flows without axial symmetry.

\section{Conclusions}
\label{sec:conclusions}

We have developed a reduced kinetic model for non-reacting rarefied CO\(_2\) that divides the three vibrational modes into two groups while evolving translational and rotational energies separately. The model evaluates vibrational energy exchange using reconstructed level populations and transition rates from the FHO model, and describes kinetic transport through velocity distribution functions, providing a more detailed description of rarefied CO\(_2\) flows. Coupling the model with the GSIS framework has further improved its computational efficiency in multiscale steady-state simulations.

Comparisons with state-resolved DSMC have shown that the model reproduces vibrational energy redistribution and the approach to equilibrium in homogeneous relaxation, as well as the main features of translational heating, rotational response and delayed vibrational excitation in normal shocks. The cylinder results have shown that, as the Knudsen number increases, the windward heated region broadens and temperature differences among the energy modes become more pronounced. The Mars entry capsule case has further demonstrated the importance of kinetic transport for accurately predicting temperature distributions and surface loads in three-dimensional flows. Although the macroscopic and kinetic models use the same thermodynamic relations and vibrational source mechanisms, the kinetic model has agreed more closely with DSMC. At higher rarefaction, the macroscopic model has shown appreciable deviations in wall heat flux and stresses. As rarefaction decreases, the surface loads predicted by these two models have become closer, illustrating the applicability of the present model across multiscale flow regimes.

In future work, we will extend the present formulation to account for coupled vibrational--chemical relaxation \citep{Kravchenko2026}. With these thermochemical modelling capabilities in place, shape optimisation of re-entry capsules for practical engineering applications will become viable. Deterministic solvers are especially suitable for this class of adjoint-based optimisation \citep{Zhang2026Adjoint}.

\begin{bmhead}[Funding:]
This work was supported by the National Natural Science Foundation of China (Grant No. 12450002) and the Russian Science Foundation (RSF) with the Grant No. 23-19-00241-P.
\end{bmhead}

\begin{bmhead}[Declaration of interests:]
The authors declare that they have no known competing financial interests or personal relationships that could have appeared to
influence the work reported in this paper.
\end{bmhead}

\begin{bmhead}[Data availability:]
Data will be made available on request.
\end{bmhead}

\begin{bmhead}[Acknowledgements:]
Artificial intelligence tools were used to assist with manuscript organisation, language editing and auxiliary verification scripts. The authors take full responsibility for the scientific content and its verification.
\end{bmhead}

\begin{appen}
\section{Microscopic collision construction}
\label{app:collision}
The microscopic construction specifies the energy dependence and state dependence of the transition cross-sections used in the particle collision rule and the reduced thermal rates.

\subsection{Reservoir-changing transitions}
For the de-excitation directions in \eqref{eq:transitions} starting from state $\boldsymbol i=(i_1,i_2,i_3)\in\Iset$, the positive total energy gaps and state factors are
\begin{equation}
 \begin{array}{ccl}
 p & \Delta_p & n_{s,p} \\
 \hline
 0\ (VT_2) & \epsilon_2 & i_2 \\
 1\ (VV_{2-3}) & \epsilon_3-3\epsilon_2
                  & \sqrt{i_3(i_2+1)(i_2+2)(i_2+3)} \\
 2\ (VV_{1-2-3}) & \epsilon_3-\epsilon_1-\epsilon_2
                  & (i_1+1)(i_2+1)i_3.
 \end{array}
 \label{eq:fhochannels}
\end{equation}
The FHO driving parameter is evaluated using the mean incoming and outgoing relative speed of a de-excitation event,
\begin{equation}
 \bar g_p=\tfrac12\left[\sqrt{2E/\mu_r}+\sqrt{2(E+\Delta_p)/\mu_r}\right],
 \qquad \Omega_p=\frac{\Delta_p}{\hbar s_p},
 \label{eq:fhofrequency}
\end{equation}
where $s_1=2$, $s_0=s_2=1$ and $\hbar=h/(2\upi)$. Define
\begin{equation}
 q_p=\frac{\upi\Omega_p}{\alpha_F\bar g_p},\qquad
 \phi_p=\frac2\upi\arctan\sqrt{\frac{2E_M}{\mu_r\bar g_p^2}},
 \label{eq:fhophase}
\end{equation}
\begin{equation}
 \eta_p(E)=S\frac{4\upi^2\Omega_p\mu_r^2\zeta_F^2}{\alpha_F^2\hbar m_b}
 \left[\frac{\cosh((1+\phi_p)q_p)}{\sinh(2q_p)}\right]^2.
 \label{eq:fhoparameter}
\end{equation}
The constants are $S=0.0024$, $\alpha_F=4.3\times10^{10}\ \mathrm m^{-1}$, $E_M/\kb=650\ \mathrm K$, $\zeta_F=1/2$ and $m_b=m_Cm_O/[2(m_C+2m_O)]$, with $m_C=12.0107\ \mathrm u$ and $m_O=15.9994\ \mathrm u$. The three reservoir-changing families use the bending effective mass $m_b$.

With the dimensionless argument $z=n_{s,p}\eta_p(E)$ and the series-matched exponential transition factors $P_p(z)$ given in \eqref{eq:fhofactorsmain}, the de-excitation cross-section is $\sigma_p^\downarrow(E)=\sigma_c(E)P_p(z)$, with the carrier
\begin{equation}
 \sigma_c(E)=\frac{\sigma_D(E)}2
             \frac{2\sigma_D(E)+\sigma_\eta(E)}{2\sigma_D(E)-\sigma_\eta(E)},
 \qquad
 \begin{cases}
 \sigma_D(E)=A_D(E/\kb),\\
 \sigma_\eta(E)=A_\eta(E/\kb).
 \end{cases}
 \label{eq:carrier}
\end{equation}
The functions $A_D,A_\eta$ are defined in \eqref{eq:collisionintegrals}. This inelastic carrier is distinct from the background VSS cross-section.

For an aggregate de-excitation $\boldsymbol i\to\boldsymbol j$ of gap $\Delta>0$, reciprocity gives
\begin{equation}
 \sigma_{\boldsymbol j\boldsymbol i}^{\uparrow}(E)=
 \begin{cases}
 \displaystyle\frac{g_{\boldsymbol i}}{g_{\boldsymbol j}}
 \frac{E-\Delta}{E}\sigma_{\boldsymbol i\boldsymbol j}^{\downarrow}(E-\Delta),
                       &E>\Delta,\\
 0,&E\leq\Delta.
 \end{cases}
 \label{eq:reciprocity}
\end{equation}
Substitution into the Maxwellian average \eqref{eq:thermalrate} gives \eqref{eq:ratedb}. The incident-energy shift and translational phase-space ratio ensure detailed balance.

\subsection{Same-mode and additional candidate transitions}
A same-mode intermolecular event transfers one quantum from a donor of occupation $A$ to a receiver of occupation $B$, $(A,B)\to(A-1,B+1)$. Each donor role is included separately for an unordered pair. Let $P(z)=z\exp(-z)$ and
\begin{equation}
 \xi_j(E)=\frac{S_{VV}\mu_r\alpha_F^2E}{8m_j^2\omega_j^2},
 \qquad \omega_j=\epsilon_j/\hbar,
 \label{eq:samevvdriving}
\end{equation}
where $S_{VV}=0.04$ and
\begin{equation}
 (m_1,m_2,m_3)=\left(m_O,\frac{m_Cm_O}{2(m_C+2m_O)},
                            \frac{m_Cm_O}{m_C+2m_O}\right).
 \label{eq:oscillatormasses}
\end{equation}
For modes 1 and 3, $\sigma_{VV,j}=\sigma_c P(A(B+1)\xi_j)$. For the aggregate bending mode the adopted degeneracy average is
\begin{equation}
 \sigma_{VV,2}(A,B;E)=\sigma_c(E)\frac4{(A+1)(B+1)}
       \sum_{a=1}^{A}\sum_{b=1}^{B+1}P(ab\xi_2(E)).
 \label{eq:bendingvv}
\end{equation}
The endpoint constraints are enforced before event selection. These exactly resonant same-mode events conserve the pair energy in each participating mode, and leave the velocities unchanged in the forward-scattering realisation.

The direct-stretch candidates are $VT_1:(i_1,i_2,i_3)\to(i_1-1,i_2,i_3)$ and $VT_3:(i_1,i_2,i_3)\to(i_1,i_2,i_3-1)$, with gaps $\epsilon_1,\epsilon_3$ and state factors $i_1,i_3$. They use \eqref{eq:fhofrequency}--\eqref{eq:fhoparameter} with $s=1$, the respective oscillator masses $m_1,m_3$, the common coefficient $S_{VT_{1,3}}$, and $P(z)=z\exp(-z)$. The candidate intramolecular exchange is
\begin{equation}
 VV_{1-2}:(i_1,i_2,i_3)\longrightarrow(i_1-1,i_2+2,i_3),\qquad
 \Delta_{12}=\epsilon_1-2\epsilon_2>0.
 \label{eq:candidatevv12}
\end{equation}
Its state factor is $i_1(i_2+1)(i_2+2)$; its driving parameter uses the bending mass, $s=1$, coefficient $S_{VV_{1-2}}$ and the same exponential probability. Reverse transitions follow \eqref{eq:reciprocity}, including bending degeneracy. The coefficients and activation combinations are those in table~\ref{tab:channels}. The $VV_{1-2}$ expression is a candidate extension of the adopted rate model.

\section{Numerical sensitivity}
\label{app:numerics}

Numerical sensitivity is assessed for the Mach-10 shock and the reference cylinder flow at $\Knud_R=0.1$. The comparisons separate spatial resolution, velocity resolution, particle weight and time step. The refined, higher-particle or smaller-step member of each pair is the reference. For a field $q$ and reference $q_{\mathrm{ref}}$, the relative differences are
\begin{equation}
 E_2(q)=\left[\frac{\sum_i w_i(q_i-q_{\mathrm{ref},i})^2}
                         {\sum_i w_iq_{\mathrm{ref},i}^2}\right]^{1/2},\quad
 E_\infty(q)=\frac{\max_i|q_i-q_{\mathrm{ref},i}|}
                         {\max_i|q_{\mathrm{ref},i}|}.
 \label{eq:resolutionmeasures}
\end{equation}

Both are reported as percentages. The weights $w_i$ are trapezoidal spatial weights on the common finite-data intervals. Missing intervals are excluded from numerator and denominator without interpolation across gaps. The paired DSMC comparisons use one seed lineage per configuration and matched physical sampling durations; their differences include residual sampling fluctuations.

\subsection{Normal-shock resolution}
The CIS spatial check increases $1481$ nodes to $2961$ at fixed $161$ velocity nodes. The velocity check instead increases $161$ nodes to $321$ at fixed spatial grid and velocity domain. Each CIS calculation is stopped at the first full step for which the volume-weighted relative $L_2$ changes in both $\rho$ and $T_t$ fall below $10^{-5}$, corresponding to $3491$, $4538$ and $3493$ iterations for the baseline, spatially refined and velocity-refined grids, respectively. DSMC particle sensitivity halves the particle weight at $15\,500$ collision cells and fixed time step. Cell sensitivity compares $15\,500$ with $31\,000$ cells at this reduced weight. The time-step check halves $11.29\ \mathrm{ns}$ while retaining the baseline cell count and weight.

These resolution comparisons locate the front at the first upward crossing of $T_\infty+0.6(T_{t,\max}-T_\infty)$ before the main translational-temperature peak. Every field in a solution shares $X_f=(x-x_f)/\lambda_\infty$, and table~\ref{tab:shock-sensitivity} uses $-30\leq X_f\leq100$. This front criterion is specific to the resolution comparisons; the model-comparison figures use the alignment described in \S\ref{sec:shocks}. The DSMC pairs use approximately $\lambda_\infty$ diagnostic bins and a common physical sampling window of $11.294$--$13.553\ \mathrm{ms}$, with twice as many sampling steps in the half-step calculation.

\begin{table}
 \centering\small
 \setlength{\tabcolsep}{2pt}
 \begin{tabular}{llrrrrrr}
 \toprule
 Check & Measure & $\rho$ & $u$ & $T_t$ & $T_r$ & $T_{12}$ & $T_3$ \\
 \midrule
 CIS space & $E_2$ & $0.59\%$ & $0.28\%$ & $0.46\%$ & $0.40\%$ & $0.25\%$ & $0.21\%$ \\
  & $E_\infty$ & $1.40\%$ & $0.94\%$ & $1.39\%$ & $0.80\%$ & $0.59\%$ & $0.43\%$ \\
 \addlinespace[2pt]
 CIS velocity & $E_2$ & $0.0011\%$ & $0.0005\%$ & $0.0010\%$ & $0.0008\%$ & $0.0006\%$ & $0.0006\%$ \\
  & $E_\infty$ & $0.0021\%$ & $0.0028\%$ & $0.0053\%$ & $0.0024\%$ & $0.0014\%$ & $0.0014\%$ \\
 \addlinespace[2pt]
 DSMC particles & $E_2$ & $0.27\%$ & $0.21\%$ & $0.29\%$ & $0.25\%$ & $0.26\%$ & $0.29\%^{\dagger}$ \\
  & $E_\infty$ & $0.69\%$ & $1.05\%$ & $1.14\%$ & $0.82\%$ & $0.57\%$ & $0.73\%^{\dagger}$ \\
 \addlinespace[2pt]
 DSMC cells & $E_2$ & $0.20\%$ & $0.13\%$ & $0.21\%$ & $0.20\%$ & $0.15\%$ & $0.56\%$ \\
  & $E_\infty$ & $0.62\%$ & $0.52\%$ & $0.87\%$ & $0.48\%$ & $0.45\%$ & $2.07\%$ \\
 \addlinespace[2pt]
 DSMC time step & $E_2$ & $0.38\%$ & $0.42\%$ & $0.64\%$ & $0.40\%$ & $0.27\%$ & $0.34\%^{\dagger}$ \\
  & $E_\infty$ & $1.20\%$ & $2.24\%$ & $3.22\%$ & $1.39\%$ & $0.65\%$ & $1.48\%^{\dagger}$ \\
 \bottomrule
 \end{tabular}
 \caption{Normal-shock numerical sensitivity at $\Mach_\infty=10$.}
 \label{tab:shock-sensitivity}
\end{table}

All shock $E_2$ differences are at most $0.64\%$, with the largest value arising in the DSMC time-step comparison for $T_t$ (and at most $0.59\%$ for CIS spatial refinement, occurring in $\rho$). Increasing the CIS velocity resolution produces substantially smaller differences ($E_2\leq0.0011\%$). The daggered $T_3$ entries use common resolved-excitation support covering $81.65\%$ of the comparison interval.

\subsection{Cylinder resolution}
The following CIS records verify spatial refinement for the underlying kinetic discretisation; they are distinct from the production GSIS cylinder calculations in \S\ref{sec:cylinder}, which adopt a finer mesh of $144\,000$ cells ($200\times720$). The CIS grids G1, G2 and G3 contain $19\,600$, $40\,000$ and $78\,400$ cells, respectively, with the same $61\times61$ velocity grid, reaching the $10^{-5}$ relative $L_2$ update criterion in both $\rho$ and $T_t$ after $1400$, $1713$ and $2128$ iterations. DSMC particle sensitivity reduces the baseline weight to one quarter at $162\,580$ cells. Cell sensitivity then compares $162\,580$ with $351\,676$ cells at the same reduced weight. Both DSMC pairs use seed $104729$, step $10\ \mathrm{ns}$ and sampling interval $3.0$--$3.6\ \mathrm{ms}$.

Table~\ref{tab:cylinder-sensitivity} compares the centreline over the common range $-2.40\leq x/R_c\leq-1.01$. Its surface measures use paired folded-half-circle $2^\circ$ bin means, with centres $1^\circ,3^\circ,\ldots,179^\circ$.

\begin{table}
 \centering\small
 \setlength{\tabcolsep}{2pt}
 \begin{tabular}{llrrrrrrrr}
 \toprule
 Check & Measure & $\rho$ & $u$ & $T_t$ & $T_r$ & $T_{12}$ & $T_3$ & $C_p$ & $C_h$ \\
 \midrule
 CIS G1$\to$G2 & $E_2$ & $1.87\%$ & $0.73\%$ & $1.43\%$ & $1.71\%$ & $0.90\%$ & $0.83\%$ & $0.43\%$ & $1.99\%$ \\
  & $E_\infty$ & $2.29\%$ & $1.54\%$ & $1.67\%$ & $2.16\%$ & $1.08\%$ & $0.93\%$ & $0.55\%$ & $2.38\%$ \\
 \addlinespace[2pt]
 CIS G2$\to$G3 & $E_2$ & $1.49\%$ & $0.51\%$ & $1.01\%$ & $1.22\%$ & $0.64\%$ & $0.59\%$ & $0.25\%$ & $1.31\%$ \\
  & $E_\infty$ & $2.09\%$ & $1.10\%$ & $1.17\%$ & $1.53\%$ & $0.77\%$ & $0.68\%$ & $0.33\%$ & $1.55\%$ \\
 \addlinespace[2pt]
 DSMC particles & $E_2$ & $1.89\%$ & $0.45\%$ & $1.78\%$ & $1.75\%$ & $1.00\%$ & $3.85\%^{\dagger}$ & $0.40\%$ & $1.56\%$ \\
  & $E_\infty$ & $1.59\%$ & $1.18\%$ & $3.08\%$ & $2.47\%$ & $1.39\%$ & $7.37\%^{\dagger}$ & $0.58\%$ & $2.53\%$ \\
 \addlinespace[2pt]
 DSMC cells & $E_2$ & $3.88\%$ & $0.38\%$ & $0.82\%$ & $1.17\%$ & $0.73\%$ & $4.37\%^{\dagger}$ & $0.31\%$ & $0.71\%$ \\
  & $E_\infty$ & $7.73\%$ & $1.20\%$ & $1.85\%$ & $2.16\%$ & $1.62\%$ & $8.20\%^{\dagger}$ & $0.56\%$ & $1.38\%$ \\
 \bottomrule
 \end{tabular}
 \caption{Cylinder numerical sensitivity at $\Mach_\infty=10$, $\Knud_R=0.1$.}
 \label{tab:cylinder-sensitivity}
\end{table}

From G2 to G3, the cylinder $E_2$ differences range from $0.25\%$ for $C_p$ to $1.49\%$ for $\rho$, with $1.31\%$ for $C_h$. In the DSMC cell check, density has $E_\infty=7.73\%$; the $T_3$ particle and cell checks give $7.37\%$ and $8.20\%$. Sparse asymmetric-stretch excitation makes $T_3$ the most sampling-sensitive temperature. Its daggered entries cover $66.63\%$ and $74.57\%$ of the centreline interval for the particle and cell checks, respectively.
\section{Sensitivity to additional collision channels}
\label{app:channelsensitivity}

The additional-channel comparison examines how the four retained temperatures change when the baseline collision network is enlarged. The Mach-10 DSMC normal shock is used with the background collision model, same-mode intermolecular VV exchange ($S_{VV}=0.04$) and caloric functions held fixed. Starting from the baseline set $\mathcal C_0$ containing the three families in \eqref{eq:transitions}, the enlarged configurations add direct $VT_1$ and $VT_3$ transitions ($\mathcal C_{VT}$), the near-resonant intramolecular $VV_{1-2}$ channel ($\mathcal C_{12}$), or all three candidate channels together ($\mathcal C_{\mathrm{all}}$), as defined in appendix~\ref{app:collision}. Each configuration is averaged over three independent DSMC realisations and aligned using its pooled density midpoint $x_s$ defined by $\rho(x_s)=(\rho_\infty+\rho_2)/2$, with scaled coordinate $X_\rho=(x-x_s)/\lambda_\infty$, where $\rho_2$ is the downstream equilibrium density.

The temperature sensitivity relative to $\mathcal C_0$ is quantified by the relative $L_2$ difference $E_2(T_\alpha)$ ($\alpha\in\{t,r,12,3\}$) defined in \eqref{eq:resolutionmeasures}. To separate effects across the shock front from those in the downstream vibrational relaxation zone, table~\ref{tab:channels} reports $E_2$ for each temperature over the full comparison domain ($-20\leq X_\rho\leq90$), the shock-front region ($-20\leq X_\rho\leq10$) and the relaxation region ($10\leq X_\rho\leq90$). For $T_3$, all intervals are restricted to the common observed-excitation support $X_\rho\geq-7$.

\begin{table}
 \centering\small
 \setlength{\tabcolsep}{3pt}
 \begin{tabular}{lllccrrrr}
 \toprule
 Set & Additional families & Region & $S_{VT_{1,3}}$ & $S_{VV_{1-2}}$ & $E_2(T_t)$ & $E_2(T_r)$ & $E_2(T_{12})$ & $E_2(T_3)^{\dagger}$ \\
 \midrule
 $\mathcal C_0$ & None & Reference & $0$ & $0$ & --- & --- & --- & --- \\
 \addlinespace[2pt]
 $\mathcal C_{VT}$ & $VT_1$, $VT_3$ & Full & $0.0024$ & $0$ & $0.47\%$ & $0.46\%$ & $0.29\%$ & $0.32\%$ \\
  & & Front & & & $0.74\%$ & $0.77\%$ & $0.45\%$ & $0.45\%$ \\
  & & Relaxation & & & $0.25\%$ & $0.30\%$ & $0.28\%$ & $0.31\%$ \\
 \addlinespace[2pt]
 $\mathcal C_{12}$ & $VV_{1-2}$ & Full & $0$ & $0.0024$ & $1.07\%$ & $0.58\%$ & $0.32\%$ & $0.40\%$ \\
  & & Front & & & $1.85\%$ & $1.02\%$ & $0.79\%$ & $1.05\%$ \\
  & & Relaxation & & & $0.28\%$ & $0.33\%$ & $0.28\%$ & $0.33\%$ \\
 \addlinespace[2pt]
 $\mathcal C_{\mathrm{all}}$ & $VT_1$, $VT_3$, $VV_{1-2}$ & Full & $0.0024$ & $0.0024$ & $1.11\%$ & $0.67\%$ & $0.42\%$ & $0.49\%$ \\
  & & Front & & & $1.87\%$ & $1.11\%$ & $1.01\%$ & $1.12\%$ \\
  & & Relaxation & & & $0.41\%$ & $0.44\%$ & $0.38\%$ & $0.44\%$ \\
 \bottomrule
 \end{tabular}
 \caption{Additional-channel configurations and relative $L_2$ temperature differences $E_2$ relative to $\mathcal C_0$ in the Mach-10 DSMC shock across the full domain ($-20\leq X_\rho\leq90$), the shock front ($-20\leq X_\rho\leq10$) and the downstream relaxation region ($10\leq X_\rho\leq90$). Daggered $T_3$ entries use the common observed-excitation support $X_\rho\geq-7$.}
 \label{tab:channels}
\end{table}

Across all three enlarged networks, the global relative $L_2$ differences over the full domain remain at most $1.11\%$ for $T_t$, $0.67\%$ for $T_r$, $0.42\%$ for $T_{12}$ and $0.49\%$ for $T_3$, confirming the $<2\%$ global bound quoted in \S\ref{sec:microtransitions}. The differences are somewhat larger across the steep shock front ($0.45$--$1.87\%$, where statistical and shock-position variability is highest) but still stay below $2\%$ for every temperature, and they fall to $0.25$--$0.44\%$ in the downstream relaxation region.

A channel affects a retained temperature through its net signed energy transfer. Forward and reverse transitions may nearly balance, so even relatively frequent events need not produce a large net change in the grouped energies. For the candidate rates tested here, the direct-stretch transitions $VT_1$ and $VT_3$ have only a minor effect on all four temperatures. The near-resonant $VV_{1-2}$ channel mainly redistributes vibrational populations within the $(1,2)$ group, while its small energy defect introduces a weak direct energy exchange with translation and slightly modifies subsequent exchange with the other reservoirs. A dedicated rate calibration would further refine this intragroup dynamics, but the reduced three-channel network captures the temperature profiles accurately for the conditions studied here.

\vspace{1cm}
\end{appen}

\bibliographystyle{jfm}
\bibliography{references}
\end{document}